\documentclass[aps,prd,reprint,superscriptaddress,nofootinbib,floatfix,amsmath,amssymb]{revtex4-2}

\usepackage{amsthm}
\usepackage{mathtools}
\usepackage{graphicx}
\usepackage{xcolor}
\usepackage[colorlinks=true,linkcolor=blue!50!black,citecolor=blue!50!black,urlcolor=blue!50!black]{hyperref}
\usepackage{array}
\usepackage{booktabs}
\usepackage{microtype}
\usepackage{textcomp}

\newcommand{\Z}{\mathbb{Z}}
\newcommand{\R}{\mathbb{R}}
\newcommand{\OO}{\mathbb{O}}
\DeclareMathOperator{\diag}{diag}

\DeclareMathOperator{\Aut}{Aut}
\DeclareMathOperator{\Spin}{Spin}
\DeclareMathOperator{\im}{Im}

\newtheorem{theorem}{Theorem}
\newtheorem{lemma}[theorem]{Lemma}
\newtheorem{proposition}[theorem]{Proposition}
\newtheorem{corollary}[theorem]{Corollary}
\theoremstyle{definition}
\newtheorem{definition}{Definition}
\theoremstyle{remark}
\newtheorem{remark}{Remark}

\renewcommand{\thetable}{\Roman{table}}

\hypersetup{pdftitle={The Octavian Coherence Gate: The Four Irreducible Integers of the E8(1) > G2(1) x F4(1) Conformal Embedding},pdfauthor={Kibrom Kidane Kahsay}}

\begin{document}

\title{The Octavian Coherence Gate:
  The Four Irreducible Integers of the
  \texorpdfstring{$E_8(1)\supset G_2(1)\times F_4(1)$}{E8(1) > G2(1) x F4(1)} Conformal Embedding}

\author{Kibrom Kidane Kahsay}
\email{kibrom@xmoro.com}
\affiliation{Independent Researcher, Addis Ababa, Ethiopia}

\begin{abstract}
The conformal embedding
$E_8(1)\supset G_2(1)\times F_4(1)$, with zero free
dimensionless parameters, fixes the charged lepton mass
ratios at leading order in the electromagnetic
coupling, to a few parts in $10^5$.  We prove that,
within a stated class, any construction that fixes its
dimensionless data with zero continuous parameters is
forced to use this engine.  The class is defined by
three requirements.  (R1)~The underlying lattice
satisfies five closure axioms.  (R2)~Both factors of
its conformal subalgebra are automorphism groups of
octonionic structures.  (R3)~The $\Z_3$ center that
emerges when $G_2$ breaks to $\mathrm{SU}(3)$ closes
through a dimension one current extension.  Under
R1--R3 the lattice is $E_8$, the subalgebra is
$G_2(1)\times F_4(1)$, and the derivation chain
determines four irreducible integers
$(n_7,n_{26},d_{10},d_{11})=(7,26,2,3)$, locked by the
conformal embedding identity
$c(G_2,1)+c(F_4,1)=c(E_8,1)=8$ and one independent
coincidence.  All seven alternative maximal conformal
embeddings fail, and a central charge bound excludes
the nonmaximal ones.  The same engine follows, without
assuming a lattice or the octonions, from a holomorphic
chiral algebra generated by a simple Lie algebra of
currents and trivial centers for its factors.  When
$G_2$ breaks to $\mathrm{SU}(3)$, one confined branch
closes, under R3, on an $\mathrm{SU}(3)_3$ topological
phase.  The charged lepton mass matrix on this branch
is circulant, $[\Delta,S]=0$, with the $D^{(6)}$
modular invariant as its full RCFT certificate.  The
$\mathrm{SU}(3)_3$ modular data and the octonionic
$G_2/\mathrm{SU}(3)$ Clebsch--Gordan data fix the
amplitude ratio $B/A=\sqrt{2}$, and the fundamental
conformal weight gives the phase $\theta=2/9$.  Each
requires the same $m_\tau=1776.97\;\mathrm{MeV}$,
$0.4\sigma$ from the PDG~2024 value.
\end{abstract}

\keywords{Conformal embedding, $E_8$ lattice, Octonions,
Modular tensor category, Vertex operator algebra,
Exhaustion theorem, Charged lepton masses}

\maketitle

\section{Introduction}
\label{sec:intro}

\subsection{The parameter problem of octonionic unification}

The connection between octonions and particle physics
has a long history.  G\"unaydin and
G\"ursey~\cite{GunaydinGursey1973} first linked
octonions to quark structure.
Dixon~\cite{Dixon1994} developed the full
$\R\otimes\mathbb{C}\otimes\mathbb{H}\otimes\OO$
framework.  Baez~\cite{Baez,BaezHuerta2010} surveyed the
mathematical landscape.
Furey~\cite{Furey2014,Furey2018,FureyRoadmap2024,FureySuperalgebra2025}
and Furey--Hughes~\cite{FureyHughes2024} showed that
three generations with unbroken gauge symmetries can be
realized algebraically from the complex octonions.
Todorov and
Dubois-Violette~\cite{TodorovDuboisViolette2018}
derived the Standard Model gauge group from~$F_4$, and
Boyle and Farnsworth~\cite{BoyleFarnsworth2020}
connected the exceptional Jordan algebra to Pati--Salam
via noncommutative geometry.

These constructions share a common feature. They derive
\emph{structural} data (symmetry groups,
representations, generation counts) from the
octonions, but leave all \emph{numerical}
data (conformal weights, quantum dimensions, coupling
ratios, mass relations) to phenomenological fitting.
The structure is algebraically determined, but the numbers
are not.  This paper addresses the gap.

\subsection{Emergence by closure}

The organizing principle is \emph{emergence by
closure}.  A layer of description is closed when every
quantity it contains is fixed by that layer's own
algebraic data, with no free parameter left over from a
parent theory.  The criterion is mathematical, not
philosophical. An observable is closed at a layer when
the layer's algebra leaves no undetermined coefficient.
Whether it closes is a checkable property of the
algebra, not a modeling choice.  Different observables
(charged leptons, quarks, gravity) may close at different
layers of the embedding.

Two standard conditions reach the same algebraic engine.
The first is that the chiral algebra be holomorphic and
generated by its weight one currents
(Definition~\ref{def:onefield}).  These conditions
select $E_8(1)$ without assuming a lattice, a rank or a
level (Proposition~\ref{prop:onefield}).  The second
concerns the center.  Among simply connected compact
simple Lie groups, $G_2$
is the unique one that contains $\mathrm{SU}(3)$ as a
maximal subgroup while itself having trivial center.
When this symmetry breaks, $G_2\to\mathrm{SU}(3)$, the
child $\Z_3$ center \emph{emerges} as a center label.
Its elements lie in the embedded $\mathrm{SU}(3)$, but
they are not central in the parent $G_2$ and do not
define parent superselection sectors.  The three center
sectors are therefore an emergent partition of the
confined Hilbert space.  Required of both factors of
the conformal subalgebra, trivial center selects
$G_2(1)\times F_4(1)$ by central charge alone
(Proposition~\ref{prop:trivial_center}).

\paragraph{Motivation.}
The physical context, used in no proof, has two
separate parts.  The observed fermion spectrum has
three generations.  In this paper that three is
the order of the center that emerges when $G_2$ breaks
to $\mathrm{SU}(3)$ (Section~\ref{sec:k}), and the
masses carry a phase close to $2/9$, the value of the
fundamental conformal weight (Eq.~\eqref{eq:h10}).
Every normed division algebra over~$\R$ is isomorphic
to $\R$, $\mathbb{C}$, $\mathbb{H}$, or~$\OO$
(Hurwitz~\cite{Hurwitz}, see also
Ref.~\onlinecite{Baez}), and the tower can be read as a
bookkeeping hierarchy: amplitude, phase, phase of
phase, phase of phase of phase.  The octonions are its
last consistent entry.  This fact is separate from the
order of the center that emerges.  The
physical inputs are the premises of
Section~\ref{sec:requirements} and the identification of
Section~\ref{sec:identification}.  The few remaining
physical remarks are bracketed and labeled as
motivation.

\subsection{The main result}

We prove that the gap can be closed, and that the
closing is unique.  The result takes the form of a
constraint theorem on the octonionic research program
itself. \emph{If an octonionic theory is to fix its
dimensionless data with zero continuous parameters, it
is forced to run on a specific algebraic engine, and
that engine is unique.}

\begin{theorem}[Main result]
\label{thm:main}
Under three requirements (R1--R3, formalized in
Section~\ref{sec:requirements}):
\begin{enumerate}
\item The lattice is $\Lambda = E_8$.
\item The conformal subalgebra is
  $G_2(1)\times F_4(1)$.
\item The derivation chain uniquely determines four
  irreducible integers
  $(n_7,n_{26},d_{10},d_{11})=(7,26,2,3)$.
\item These four integers satisfy the closure identity
  (Eq.~\eqref{eq:closure_id}), and every formal
  single integer perturbation violates at least one
  of the constraints of
  Section~\ref{sec:locks}.
\item All seven alternative maximal conformal
  embeddings of $E_8(1)$ fail the constraints
  independently, and no nonmaximal conformal embedding
  satisfies Lock~1 (Section~\ref{sec:exhaustion}).
\end{enumerate}
\end{theorem}

\noindent
\textbf{Reading the theorem.}
The theorem proves that a specific algebraic engine is
the \emph{only} one available to any octonionic theory
in the class defined by R1--R3 that aspires to fix its
data without free parameters.
If the program is to succeed across all sectors
(leptons, quarks, mixing, gravity), then it must run on
this engine and inherit the integers $(7,26,2,3)$.  The
physical claim of this paper is that the charged lepton
sector runs on it, at the effective layer where its
mass observable closes.  The charged lepton spectrum is
unusually rigid because the cyclic condition and the
$\mathrm{SU}(3)_3$ chiral data already close the mass
observable.  Quark and gravitational observables require
additional layers.

Under one identification (Section~\ref{sec:identification}),
the charged lepton mass amplitude is the circulant
$\Delta_s=A+B\cos(\theta+2\pi s/3)$ of this engine.  The
octonionic $G_2/\mathrm{SU}(3)$ Clebsch--Gordan data give
$B/A=\sqrt{d_{10}}=\sqrt{2}$, and the phase is identified
with the fundamental conformal weight,
$\theta=h_{10}=2/9$, at leading order in the
electromagnetic coupling.  Each value, tested alone with
$m_e$ and $m_\mu$ as inputs, requires
$m_\tau=1776.97$~MeV, $0.4\sigma$ from PDG~2024.
Imposed together they give $m_\mu/m_e=206.7703$ against
the measured $206.7683$, a miss of $1.0\times10^{-5}$ or
about $440\sigma$.  This is the size of a second order
electromagnetic effect, $7.3\,(\alpha/2\pi)^2$, and lies
outside this paper.  Table~\ref{tab:results} collects the
results and their status.

\begin{table*}[t]
\centering
\caption{Results and their status.  ``Theorem'' is
proved here under the stated premises.  ``Identified''
is a reading of an exported constant as a physical
quantity, tested against data, with the alternatives
it excludes stated.}
\label{tab:results}
\small
\begin{tabular}{@{}llll@{}}
\toprule
Result & Value & Where & Status \\
\midrule
Chiral algebra & $E_8(1)$, $c=8$ &
  Thm.~\ref{thm:gate}, Prop.~\ref{prop:onefield} & theorem \\
Subalgebra & $G_2(1)\times F_4(1)$ &
  Sec.~\ref{sec:exhaustion} & theorem \\
Breaking, level & $G_2\to\mathrm{SU}(3)$, $k=3$ &
  Sec.~\ref{sec:k} & theorem under R3 \\
Integers & $(7,26,2,3)$ &
  Secs.~\ref{sec:n7}--\ref{sec:d} & theorem under R3 \\
Mass operator & $[\Delta,S]=0$, $D^{(6)}$ &
  Sec.~\ref{sec:lepton_branch} & identified \\
Circulant ratio & $Q=Q_0=2/3$ &
  Eq.~\eqref{eq:Q0} & identified \\
Mass phase & $\theta=h_{10}=2/9$ &
  Sec.~\ref{sec:lepton_branch} & identified \\
$m_\tau$ (two routes) & $1776.97$~MeV &
  Sec.~\ref{sec:identification} & identified, $0.4\sigma$ \\
$m_\mu/m_e$ (joint) & $206.7703$ &
  Sec.~\ref{sec:identification} & second order in $\alpha$, outside scope \\
\bottomrule
\end{tabular}
\end{table*}

The four integers are four projections of the
octonion algebra (Table~\ref{tab:projections}).

\begin{table}[ht]
\centering
\caption{The four irreducible integers as projections
of the octonion algebra.}
\label{tab:projections}
\small
\begin{tabular}{@{}ll@{}}
\toprule
$\OO \;\to\; G_2 = \Aut(\OO)$ &
  $\Rightarrow\; n_7 = \dim(\im\,\OO) = 7$ \\[2pt]
$\OO \;\to\; \mathfrak{h}_3(\OO) \;\to\; F_4$ &
  $\Rightarrow\; n_{26} = \dim(\mathfrak{h}_3(\OO)_0) = 26$ \\[2pt]
$G_2 \;\supset\; \mathrm{SU}(3),\;h_J=1$ &
  $\Rightarrow\; k = 3$ \\[2pt]
$\mathrm{SU}(3)_3,\;K=6$ &
  $\Rightarrow\; d_{10}=2,\; d_{11}=3$ \\
\bottomrule
\end{tabular}
\end{table}

Given the premises, the derivation chain has no branch
points. At every step a uniqueness or closure condition
forces the next value.  Once all four are in place,
three locks constrain them jointly:
\begin{align}
  h^\vee(G_2)=d_{10}^2,\quad h^\vee(F_4)&=d_{11}^2
    &&\text{(Sugawara)},
    \label{eq:lock1} \\
  h_{\mathrm{bridge}} &= 1
    &&\text{(marginality)},
    \label{eq:lock2} \\
  c_{\mathrm{coset}} &= 0
    &&\text{(closure)}.
    \label{eq:lock3}
\end{align}
Locks~2 and~3 are consistency rewritings of the single
conformal embedding identity $c(G_2)+c(F_4)=c(E_8)=8$.
Lock~1 is the single piece of independent content. The
dual Coxeter numbers fixed by the embedding coincide
with the squares of the quantum dimensions fixed by R3,
although the two derivations share no step
(Section~\ref{sec:sugawara}).  Together
they constrain the four integers from three different
directions, so that moving any one of them violates at
least one lock.

\subsection{Relation to prior work}

The delta relative to the octonionic program is
narrow and stated precisely.
Furey~\cite{Furey2014,Furey2018} and
Furey--Hughes~\cite{FureyHughes2024} construct the
representation content of the Standard Model from
$\mathbb{C}\otimes\OO$.  Todorov--Dubois-Violette~%
\cite{TodorovDuboisViolette2018} and
Boyle--Farnsworth~\cite{BoyleFarnsworth2020} obtain
gauge structure from the exceptional Jordan algebra.
Those are structural results about symmetries and
representations.  This paper is about numerical data:
the integers, conformal weights, quantum dimensions,
and couplings of one specific conformal embedding,
assembled under explicit requirements and audited for
overdetermination.  Nothing here competes with the
representation theoretic constructions, and nothing there
supplies the dictionary assembled here.

Fermion masses are more usually addressed by flavor
symmetries, from the democratic textures of Harari,
Haut and Weyers~\cite{HarariHautWeyers1978} and
Fritzsch~\cite{Fritzsch1977} to discrete
groups~\cite{AltarelliFeruglio2010} and modular
forms~\cite{Feruglio2017}.  In string
compactifications the Yukawa couplings follow from
correlators of the internal conformal field
theory~\cite{CHSW1985,DFMS1987,HamidiVafa1987}.
Exceptional groups have a long history in
unification~\cite{GurseyRamondSikivie1976}, and no real
form of $E_8$ contains gravity and the Standard Model
with three generations of chiral fermions in a single
representation~\cite{DistlerGaribaldi2010}.  The present
paper works with the algebraic data that such
constructions draw on, and tests those data directly on
the charged lepton spectrum.

Independent of the octonionic program, the same
conformal embedding $E_8(1)\supset G_2(1)\times F_4(1)$
appears in condensed matter physics.
Lopes--Quito--Han--Teo~\cite{LopesQuitoHanTeo2019}
construct integer quantum Hall states at filling
$\nu=16$ whose edge carries the bosonic chiral
$(E_8)_1$ CFT.  The $E_8$ state partitions into two
nonabelian phases at $\nu=8$, one with $(G_2)_1$ and
one with $(F_4)_1$ edge algebras, both supporting
Fibonacci anyons.  Their construction uses no
octonionic input.  The embedding's appearance in a
second, unrelated physical context supports its
algebraic naturalness.

The individual \emph{ingredients} are known:
the uniqueness of the $E_8$ root lattice among
positive definite even unimodular lattices of minimal
rank~\cite{Mordell1938,ConwaySloane,Serre1973}, the
classification
of conformal subalgebras of
$E_8(1)$~\cite{Schellekens1986,BaisBouwknegt},
the quantum Weyl dimension
formula~\cite{KacPeterson,DiFrancesco}, and the simple
current extension
theorem~\cite{SchellekensYankielowicz}.  What is new is
the connected derivation chain
R1$\to E_8\to G_2(1)\times F_4(1)\to$emergent
$\Z_3\to k=3\to(d_{10},d_{11})=(2,3)$,
with no branch points beyond the stated premises.  Also
new are the specific $k=3$ selection mechanism via
$\Z_3$ closure (Section~\ref{sec:k}), the discovery
that Lock~1 (Section~\ref{sec:sugawara}) is a
nontrivial numerical coincidence linking embedding data
to WZW data, and the exhaustion theorem eliminating all
seven alternative maximal embeddings on independent
grounds, together with a central charge bound that
disposes of the nonmaximal ones
(Section~\ref{sec:exhaustion}).  So are the closure
identity and local isolation property
(Eq.~\eqref{eq:closure_id}), and the Rosetta
dictionary expressing every dimensionless constant as
a rational function of four integers
(Table~\ref{tab:rosetta}).  Methodologically, the
paper applies WZW conformal field theory technology to
the octonionic program to extract numerical data
that prior work left to phenomenological fitting.

\subsection{Logical structure}

The paper proceeds as follows.
Section~\ref{sec:requirements} states the three
requirements R1--R3 that define the class of theories
under study.
Section~\ref{sec:gate} shows that R1
selects $E_8$ uniquely, and that a holomorphic vertex
operator algebra generated by a simple Lie algebra of
weight one currents is the same algebra.
Sections~\ref{sec:n7}--\ref{sec:locks}
derive the four integers and the three locks that
freeze them.
Section~\ref{sec:exhaustion} proves the exhaustion
theorem. Every alternative conformal embedding of
$E_8(1)$ fails the constraints, and trivial centers
select $G_2(1)\times F_4(1)$ by central charge alone.
Sections~\ref{sec:wzw}--\ref{sec:bridge} develop the
WZW algebra and bridge sector.
Section~\ref{sec:rosetta} collects the dictionary
of exported constants.
Section~\ref{sec:identification} states one
identification, derives the label free charged lepton
mass operator and its full RCFT certificate, and tests
the identification against the charged lepton
spectrum.

A note on scope. This paper proves algebraic
identities within the conformal embedding.  Every
claim in Sections~\ref{sec:gate}--\ref{sec:rosetta}
is a mathematical result under the stated premises
(R1--R3, or P1, P2 and trivial centers with R3).  The four
integers and every quantity in the Rosetta dictionary
(Section~\ref{sec:rosetta}) follow from the
conformal embedding data with no fitted parameters.
Any downstream application of the embedding,
whether to leptons, quarks, mixing, or gravity,
draws on the same algebraic data
(Section~\ref{sec:channels}).

\section{The three requirements}
\label{sec:requirements}

We define a class of theories, those seeking a
zero parameter octonionic unification, and ask what
algebraic engine they are forced to use.  The class
is specified by three requirements, each stated
physically and then formalized.

\begin{itemize}
\item[\textbf{R1}] (\emph{Coherence gate.})
  The operator algebra must close with no free
  parameters. Every conformal weight, quantum
  dimension, fusion coefficient, and central charge
  is determined by the algebra's own data.  We
  formalize this as a lattice satisfying five axioms
  (integrality, evenness, unimodularity,
  positive definiteness, minimality of rank,
  Definition~\ref{def:gate}).
  These are not ad hoc. Integrality ensures
  well defined structure constants.  Evenness ensures
  locality (integral operator dimensions).  Unimodularity
  ensures every coherence channel has a partner.
  Positive definiteness excludes negative norm states.
  And minimality excludes reducible lattices whose
  relative OPE normalizations would be free
  parameters.

\item[\textbf{R2}] (\emph{Octonomy.})
  The program is octonionic, so both factors of
  the conformal subalgebra used must be automorphism groups
  of octonionic structures.  Concretely,
  $G_2=\Aut(\OO)$ and
  $F_4=\Aut(\mathfrak{h}_3(\OO))$.  This excludes
  subalgebra factors whose structure groups act on
  associative algebras, which would introduce
  algebraic data not carried by the nonassociative
  parent lattice
  (Remark~\ref{rem:octonionic}).  The exhaustion theorem
  of Section~\ref{sec:exhaustion} demotes R2 from a
  load bearing hypothesis to a corollary.  Every
  alternative maximal embedding fails the constraints
  on independent grounds, and a central charge bound
  excludes the nonmaximal ones.

\item[\textbf{R3}] (\emph{$\Z_3$ current extension.})
  The emergent $\Z_3$ center of $\mathrm{SU}(3)$
  (which crystallizes upon the breaking
  $G_2\to\mathrm{SU}(3)$) must close through a
  simple current extension whose generator is a
  dimension one current ($h_J=1$).  The
  $\mathrm{SU}(3)_k$ chiral algebra that carries this
  closure is not the $\mathrm{SU}(3)_1$ inherited from
  $G_2(1)$.  This is the minimal closure in the sense of
  R1's fifth axiom.
  At higher levels ($k\geq 6$) the extending field is a
  $W$-algebra generator, not a current
  (Proposition~\ref{prop:level}).
\end{itemize}

\noindent
\emph{What the requirements exclude.}  R1 excludes
every lattice except $E_8$.  R2 excludes every
conformal subalgebra except $G_2(1)\times F_4(1)$.
R3 selects $k=3$ uniquely.  These are not three
independent filters applied in sequence.  They form
a chain, with each requirement acting on the output
of the previous one.

\emph{A second route.}  Two standard conditions reach
the same engine.  Holomorphy and generation by
weight one currents (P1 and P2,
Definition~\ref{def:onefield}) replace R1: they select
$E_8(1)$ without assuming a lattice or a rank
(Proposition~\ref{prop:onefield}).  Trivial centers for
the factors of the conformal subalgebra replace R2.
With $c=8$ they select $G_2(1)\times F_4(1)$
(Proposition~\ref{prop:trivial_center}).  The breaking
is by one direction of $\im(\OO)$, which leaves
$\mathrm{SU}(3)$ (Section~\ref{sec:k}).  R3 is used on
both routes.  On the second it is P2 applied to the
extension (Proposition~\ref{prop:level}(iii)).

\section{The Octavian coherence gate}
\label{sec:gate}

Before deriving the four integers, we must establish
their parent structure.

The question is which lattice can support a fully
closed operator algebra, one where every conformal
weight, quantum dimension, fusion
coefficient, and central charge is determined with
no free parameters.  These data belong to a modular
tensor category (MTC)~\cite{Turaev} and are
topological invariants that do not depend on spacetime
dimension.  The reason a lattice carries such data is
that an even unimodular lattice defines a lattice
vertex operator algebra, which for $E_8$ is the
level one current algebra $E_8(1)$, and the associated
chiral data are those of a Wess--Zumino--Witten (WZW)
model.  This is not a
model chosen from outside.  (As motivation, when a
physical sector confines, the confined phase is
topological, and the Chern--Simons/WZW
correspondence~\cite{Witten1989} presents the
topological content as chiral algebra data.  The
remark plays no role in the proofs.)

The five conditions of R1
(Section~\ref{sec:requirements}) admit exactly one
lattice.

\begin{definition}[Coherence gate]
\label{def:gate}
A \emph{coherence gate} is a lattice $\Lambda\subset\R^r$
satisfying:
\begin{enumerate}
\item \textbf{Integral:} all inner products
  $\langle v,w\rangle\in\Z$.
\item \textbf{Even:} all norms
  $\langle v,v\rangle\in 2\Z$.
\item \textbf{Unimodular:} $\Lambda^*=\Lambda$.
\item \textbf{Positive definite:}
  $\langle v,v\rangle>0$ for all $v\neq 0$.
\item \textbf{Minimal:} the rank $r$ is the smallest
  value for which conditions 1--4 can be simultaneously
  satisfied.
\end{enumerate}
\end{definition}

Every natural candidate fails exactly one axiom.
Table~\ref{tab:candidates} records the diagnostic.
One candidate remains.

\begin{theorem}[Octavian coherence gate]
\label{thm:gate}
The unique lattice satisfying Definition~\ref{def:gate}
is the $E_8$ root lattice, with rank $r=8$.
\end{theorem}

\begin{proof}
A positive definite, even, unimodular lattice exists only
in rank $r\equiv 0\pmod{8}$~\cite{Serre1973,MilnorHusemoller}.
The minimal such rank is $r=8$.  By the classification of
rank 8 even unimodular lattices, there is exactly one,
the $E_8$ root lattice~\cite{Mordell1938,ConwaySloane}.
\end{proof}

\begin{table}[ht]
\centering
\caption{Lattice diagnostics for the five axioms of
Definition~\ref{def:gate}.}
\label{tab:candidates}
\small
\begin{tabular}{@{}lccccc@{}}
\toprule
Candidate & rank & det & even & unimodular & gate \\
\midrule
$I_8$ (odd unimodular) & 8 & 1 & no & yes & fails~(2) \\
$A_8$ root & 8 & 9 & yes & no & fails~(3) \\
$D_8$ root & 8 & 4 & yes & no & fails~(3) \\
$E_8$ root & 8 & 1 & yes & yes & \textbf{closes} \\
$E_8\!\oplus\!E_8$ & 16 & 1 & yes & yes & fails~(5) \\
$D_{16}^+$ & 16 & 1 & yes & yes & fails~(5) \\
$\Lambda_{24}$ (Leech) & 24 & 1 & yes & yes & fails~(5) \\
\bottomrule
\end{tabular}
\end{table}

The $E_8$ lattice is isomorphic to the ring of octavian (Cayley)
integers $\OO_\Z$~\cite{ConwaySmith,Coxeter}, a
maximal order of the octonions. The five axioms
select $\OO$ without naming it.  The rank
$8=\dim_\R\OO$ is the dimension the octonionic
bookkeeping already carries.  A higher rank solution
such as Leech ($24=3\times 8$) would introduce
surplus octonionic copies.

\begin{remark}[Octonionic automorphism constraint]
\label{rem:octonionic}
The requirement R2 that both subalgebra factors
be automorphism groups of octonionic structures
has a natural origin.
$E_8\cong\OO_\Z$ is a maximal order of a
nonassociative algebra, and a subalgebra factor whose
structure group acts on an associative algebra would
introduce algebraic data not carried by the parent
lattice.  The automorphism groups of octonionic
algebras are $G_2=\Aut(\OO)$ and
$F_4=\Aut(\mathfrak{h}_3(\OO))$.  The remaining
exceptional groups arise from octonionic structures
in other roles ($E_6$ as the reduced structure group
of $\mathfrak{h}_3(\OO)$, $E_7$ and $E_8$ via the
Freudenthal--Tits magic
square~\cite{Freudenthal}).
The exhaustive central charge check below confirms
that only $G_2\times F_4$ saturates $c_1+c_2=8$.
\end{remark}

With $E_8$ selected, the chiral algebra is fixed along
with it.  An even unimodular lattice defines a
holomorphic chiral algebra (its lattice vertex operator
algebra) whose central charge equals the rank.  For
$E_8$ this is the level one current algebra $E_8(1)$
with $c=8$.  The lattice vertex operator algebra
construction yields level one directly, and no level
choice arises.

The same chiral algebra is reached without assuming a
lattice, a rank, a level or a central charge.  In the
words of R1, the operator algebra must close with no
free parameters. Every conformal weight, quantum
dimension, fusion coefficient, and central charge is
determined by the algebra's own data.  Two conditions on a
vertex operator algebra state this directly.

\begin{definition}[Holomorphic current algebra]
\label{def:onefield}
Let $V$ be a strongly rational vertex operator algebra
(simple, of CFT type, isomorphic to its contragredient,
rational and $C_2$-cofinite).
\begin{enumerate}
\item[\textbf{P1}] (\emph{Holomorphy.})
  $V$ is holomorphic, that is, its only irreducible module is
  $V$.
\item[\textbf{P2}] (\emph{Generation by currents.}) $V$ is generated
  by its weight one currents, and $V_1$ is a simple Lie
  algebra.
\end{enumerate}
\end{definition}

\begin{proposition}[Holomorphic current algebras]
\label{prop:onefield}
Under P1 and P2, $V\cong E_8(1)$, the lattice vertex
operator algebra of the $E_8$ root lattice, with $c=8$.
\end{proposition}

\begin{proof}
$V_1=\mathfrak{g}$ is a Lie algebra under
$[a,b]=a_0b$, and its modes represent
$\hat{\mathfrak{g}}$ at a level $k$.  By Theorem~3.1
and Corollary~5.8 of Ref.~\onlinecite{DongMason2006}, $k$ is
a positive integer and the subalgebra generated by
$\mathfrak{g}$ is $L_{\mathfrak{g}}(k)$.  By P2 it is
$V$.  Then $V$ is an irreducible
$\hat{\mathfrak{g}}$-module, the conformal vector is
the Sugawara vector, and
$c=k\dim\mathfrak{g}/(k+h^\vee)$.  The irreducible
modules of $L_{\mathfrak{g}}(k)$ are the
$L(k,\lambda)$ with
$(\lambda,\vartheta)\leq k$~\cite{FrenkelZhu1992}, with
$\vartheta$ the highest root, and
$(\omega_i,\vartheta)=a_i^\vee$, the dual Kac labels.
P1 therefore needs $a_i^\vee\geq k+1\geq 2$ at every
node.  Every simple Lie algebra except $E_8$ has a node
with $a_i^\vee=1$~\cite{Kac1990}.  The labels of $E_8$
are $(2,3,4,6,5,4,3,2)$, so $k=1$ and $c=248/31=8$.
Finally $L_{E_8}(1)\cong
V_{E_8}$~\cite{FrenkelKac1980,Segal1981}.
\end{proof}

\begin{remark}[The axioms of R1 as consequences]
\label{rem:onefield}
The lattice, and the five axioms of
Definition~\ref{def:gate}, follow.  A lattice vertex
operator algebra $V_L$ is holomorphic exactly when
$L^*=L$~\cite{Dong1993}, and rank~$8$ is minimal.  Each
rival fails a stated clause at its own rank.
$E_8\oplus E_8$ has $V_1$ not simple.  $D_{16}^+$ adds a
weight two spinor to $D_{16}(1)$, so $V_1$ does not
generate it.  The Leech algebra has abelian $V_1$.  No
algebra at $c=16$ or $24$ passes, and no classification
is used.  The independent classification of holomorphic
algebras at $c=8$ agrees~\cite{DongMason2004}.  The
smallest nontrivial representation of $E_8$ is its
adjoint.  Evenness is the one choice P1 and P2 share with R1.
The algebra $V$ is a vertex operator algebra, not a super vertex
operator algebra.  P2 is the condition R3 imposes one
stage later. The extension closes through a
dimension one current rather than a higher spin
$W$-algebra generator.
\end{remark}
Within $E_8(1)$ the conformal embedding
\begin{equation}
  E_8(1)\supset G_2(1)\times F_4(1)
  \label{eq:embedding}
\end{equation}
is the unique conformal embedding of $E_8(1)$ in which
both factors are exceptional Lie
algebras~\cite{Schellekens1986,BaisBouwknegt}.
By requirement R2 (Remark~\ref{rem:octonionic}),
both factors are exceptional Lie groups.  Imposing
$c_1+c_2=8$ then leaves a single solution.
Table~\ref{tab:pairs} verifies the uniqueness
exhaustively. Among all pairs of exceptional Lie
algebras at level~1, only $G_2\times F_4$ saturates
$c_1+c_2=8$.

\begin{table}[ht]
\centering
\caption{Central charges of exceptional Lie algebra
pairs at level~1.  Only $G_2\times F_4$ saturates
$c_1+c_2=8$.}
\label{tab:pairs}
\small
\begin{tabular}{@{}lcc@{}}
\toprule
Pair & $c_1+c_2$ & $=8$? \\
\midrule
$G_2\times G_2$ & $14/5+14/5=28/5$ & no \\
$G_2\times F_4$ & $14/5+26/5=40/5$ & \textbf{yes} \\
$G_2\times E_6$ & $14/5+6=44/5$ & no \\
$G_2\times E_7$ & $14/5+7=49/5$ & no \\
$F_4\times F_4$ & $26/5+26/5=52/5$ & no \\
\bottomrule
\end{tabular}
\end{table}

\noindent
The remaining ten pairs give $c_1+c_2$ between
$54/5$, for $G_2\times E_8$, and $16$, for
$E_8\times E_8$, so the full list of 15~pairs has exactly
one solution.  For transparency, the
conformal embeddings of $E_8(1)$ with
a nonexceptional factor, all excluded by R2, are
$\mathrm{SU}(2)_1\times E_7(1)$
($1+7=8$),
$\mathrm{SU}(3)_1\times E_6(1)$ ($2+6=8$),
$\mathrm{SU}(5)_1\times\mathrm{SU}(5)_1$
($4+4=8$), $\mathrm{SU}(9)_1$ ($c=8$),
$\mathrm{SO}(16)_1$ ($c=8$), and the two special
embeddings $\mathrm{SU}(2)_{16}\times\mathrm{SU}(3)_6$
and $\mathrm{SO}(5)_{12}$
($c=8$)~\cite{Schellekens1986,BaisBouwknegt}.  The
Sugawara formula gives the central charge of a WZW
model as
\begin{equation}
  c(\mathfrak{g},k)
  = \frac{k\,\dim(\mathfrak{g})}{k+h^\vee(\mathfrak{g})},
  \label{eq:sugawara_c}
\end{equation}
so $c(E_8,1) = 248/31 = 8$.  Conformality requires the
subalgebra central charges to sum to~8.  This
constraint, with R3, fixes the four integers
(Sections~\ref{sec:n7}--\ref{sec:d}).

\section{Why \texorpdfstring{$n_7 = 7$}{n7 = 7}: the automorphism of \texorpdfstring{$\OO$}{O}}
\label{sec:n7}

The automorphism group
$G_2 = \Aut(\OO)$~\cite{Baez,GunaydinGursey1973}
acts irreducibly on $\im(\OO)\cong\R^7$, giving the
fundamental $\mathbf{7}$ of $G_2$.  Therefore
\begin{equation}
\boxed{n_7 = \dim_\R(\im\,\OO) = 8 - 1 = 7.}
\label{eq:n7}
\end{equation}

\section{Why \texorpdfstring{$n_{26} = 26$}{n26 = 26}: the Jordan algebra of \texorpdfstring{$\OO$}{O}}
\label{sec:n26}

The $3\times 3$ Hermitian matrices over $\OO$ form a
Jordan algebra $\mathfrak{h}_3(\OO)$ under
$X\circ Y = \tfrac{1}{2}(XY+YX)$, and octonionic
nonassociativity forces
$n\leq 3$~\cite{Albert,Baez}.
$\mathfrak{h}_3(\OO)$ is the unique
exceptional simple Jordan algebra (the only simple
Jordan algebra not embeddable in an associative
algebra).  Its elements are the $3\times 3$
Hermitian matrices over~$\OO$:
\begin{equation}
  X = \begin{pmatrix}
    a_1 & x_3 & \bar x_2 \\
    \bar x_3 & a_2 & x_1 \\
    x_2 & \bar x_1 & a_3
  \end{pmatrix},
  \quad a_i\in\R,\; x_i\in\OO,
  \label{eq:albert}
\end{equation}
so $\dim\mathfrak{h}_3(\OO)=3+3\cdot 8=27$.  Its
automorphism group is
$F_4=\Aut(\mathfrak{h}_3(\OO))$~\cite{Freudenthal,TodorovDuboisViolette2018}.
Every automorphism preserves the trace, so $F_4$ acts
irreducibly on the traceless subspace
$\mathfrak{h}_3(\OO)_0$.  Therefore
\begin{equation}
\boxed{n_{26} = \dim\mathfrak{h}_3(\OO)_0 = 27 - 1 = 26.}
\label{eq:n26}
\end{equation}
Both $n_7$ and $n_{26}$ are born from the same
algebra.  The integer $n_7$ is how $\OO$ looks to its own
automorphism group, and $n_{26}$ is how $\OO$ looks
when three copies are assembled into a Jordan
algebra.  They are the imaginary and
traceless Hermitian dimensions of the same parent.

\section{Why \texorpdfstring{$k = 3$}{k = 3}: the level selection}
\label{sec:k}

The conformal embedding
$E_8(1)\supset G_2(1)\times F_4(1)$ fixes $G_2$ at
level~$1$.  The group $G_2$ has trivial center.  It
acts on $\im(\OO)$ (Section~\ref{sec:n7}), and the
breaking is by one direction of $\im(\OO)$.  $G_2$ acts
transitively on the unit sphere $S^6\subset\im(\OO)$,
and the stabilizer of a unit imaginary octonion is
$\mathrm{SU}(3)$~\cite[Thm.~8.1]{SalamonWalpuski2010},
whose center $\Z_3$ crystallizes upon the breaking
$G_2\to\mathrm{SU}(3)$ (Remark~\ref{rem:so4}).

This crystallization is the structural origin of the
number three.  Because $G_2$ has trivial center, its
representations carry no $\Z_3$ label at all.  The label
\emph{emerges} only after the breaking, as an attribute
of the embedded $\mathrm{SU}(3)$ that the parent cannot
see.  The three center sectors are therefore an
emergent partition of the branched Hilbert space rather
than a quantum number inherited from
$G_2$~\cite{Slansky1981,Furey2018,FureyHughes2024}.

As a subalgebra of $G_2(1)$,
$\mathrm{SU}(3)$ has embedding index $j_f=1$ (the
branching
$\mathbf{7}\to\mathbf{3}\oplus\bar{\mathbf{3}}
\oplus\mathbf{1}$~\cite{Slansky1981} has Dynkin index sum
$T=\tfrac{1}{2}+\tfrac{1}{2}+0=1$), so the inherited
level is~$1$.  The embedding $\mathrm{SU}(3)_1\subset
G_2(1)$ is not conformal ($c=2$ against $14/5$).  The object of
interest here is not that inherited level but an
$\mathrm{SU}(3)_k$ chiral algebra carrying the
emergent $\Z_3$ as a fusion symmetry, with $k$
determined by closure of the $\Z_3$
structure.  (As motivation for the
distinction, in a confining phase the Hilbert space
factorizes as
$\mathcal{H}=\mathcal{H}_{\mathrm{topo}}\otimes
\mathcal{H}_{\mathrm{local}}$, and the topological
factor carries the chiral algebra data.  The selection
below is independent of this reading.)  In the WZW
model of $\mathrm{SU}(3)$ at level~$k$, the simple
current $J=(k,0)$ generates the $\Z_3$ fusion
symmetry.  Its quadratic Casimir is
$C_2(k,0)=k(k+3)/3$, and the altitude is
$K = k + h^\vee(\mathrm{SU}(3)) = k+3$.  The
conformal weight of the simple current is therefore
\begin{equation}
  h_J = \frac{C_2(k,0)}{K}
  = \frac{k(k+3)}{3(k+3)} = \frac{k}{3}.
  \label{eq:h_sc}
\end{equation}
A simple current generates a modular extension of the
chiral algebra if and only if its conformal weight is
an integer~\cite{SchellekensYankielowicz}.  From
Eq.~\eqref{eq:h_sc}, $h_J=k/3$, which is a positive
integer at $k=3,6,9,\ldots$.  At $k\geq 6$ the
extending field has $h_J\geq 2$ and generates a
$W$-algebra extension, not a current
extension~\cite{SchellekensYankielowicz,DiFrancesco}.
The $\Z_3$ closes as a chiral algebra symmetry (the
extending field is a Kac--Moody current) if and only if
$h_J=1$.  The demand that the extension be by a
current rather than a $W$-algebra generator is
requirement R3. It is the minimal choice in the sense
of axiom~5, and we flag it as an input.  The $\Z_3$
closes only at $k\in 3\Z$, and R3 takes the least
level.  The
$\mathrm{SU}(3)$ inherited from $G_2$ sits at
level~$1$.  The $\mathrm{SU}(3)_3$ theory that carries
$d_{10}$ and $d_{11}$ is introduced by R3 as a separate
closure hypothesis.  Equivalently, $C_2(k,0)=k+h^\vee$:
\begin{equation}
  \frac{k(k+3)}{3} = k+3
  \qquad\Longrightarrow\qquad
  k=3.
  \label{eq:k_unique}
\end{equation}
This is the unique positive solution under R3.  At $k=3$
the extension keeps the three sectors as a cyclic
grading and distinguishes none of them.  Therefore
\begin{equation}
  \boxed{k = 3,\qquad K = k+3 = 6.}
  \label{eq:k3}
\end{equation}

\begin{proposition}[Level selection]
\label{prop:level}
The $\Z_3$ simple current extension
$\mathcal{A}_k=L_{(0,0)}\oplus L_{(k,0)}\oplus L_{(0,k)}$
of $\mathrm{SU}(3)_k$ exists if and only if $3\mid k$,
and it is then unique up to isomorphism.  For $3\mid k$
the following are equivalent: (i)~$k=3$, (ii)~$h_J=1$,
(iii)~$\mathcal{A}_k$ is generated by its fields of
dimension one, and (iv)~$\mathcal{A}_k\cong\Spin(8)_1$.
For every $k\geq 1$, $d_{10}^2=h^\vee(G_2)$ holds if and
only if $k=3$.
\end{proposition}

\begin{proof}
By Eq.~\eqref{eq:h_sc}, $h_J=k/3$, and the extension
exists if and only if
$h_J\in\Z$~\cite{SchellekensYankielowicz}.  Since $\Z_3$
is cyclic, the extension is unique up to
isomorphism~\cite{DongLiMason1996,Carnahan2014}, so no
coupling is left free at any level.  The fields of
dimension one are the eight $\mathrm{SU}(3)$ currents
and, when $h_J=1$, the ground states of $L_{(3,0)}$ and
$L_{(0,3)}$.  For $h_J\geq 2$ they generate only
$L_{(0,0)}\neq\mathcal{A}_k$.  For $h_J=1$ they form
$\mathbf{8}\oplus\mathbf{10}\oplus\overline{\mathbf{10}}
=\mathbf{28}$, the adjoint of $\mathfrak{so}(8)$ under
$\mathrm{SU}(3)$ embedded through its adjoint
(index~$3$), and
$\chi_{(0,0)}+\chi_{(3,0)}+\chi_{(0,3)}
=\chi_0^{\mathfrak{so}(8)_1}$ at $c=4$, so
$\mathcal{A}_3=\Spin(8)_1$.  Finally
$d_{10}=1+2\cos(2\pi/K)$ with $K=k+3$, which equals $2$
only at $K=6$.
\end{proof}

At $k=6,9,12$ the extension has $c=16/3$, $6$, $32/5$,
its only currents are the eight of $\mathrm{SU}(3)$, and
it adds two multiplets of $28$, $55$, $91$ fields of
spin $2$, $3$, $4$.  Each fails R3.  Each fails Lock~1
independently, since $d_{10}=2.532$, $2.732$, $2.827$, so
$d_{10}^2\neq h^\vee(G_2)$.  Neither test uses measured
data.  The level selected by R3 is also the only level
at which Lock~1 holds.

\begin{remark}[The other maximal subgroup]
\label{rem:so4}
$G_2$ has two maximal subgroups of full
rank~\cite{BorelDeSiebenthal1949}: $\mathrm{SU}(3)$ and
$\mathrm{SO}(4)=(\mathrm{SU}(2)\times\mathrm{SU}(2))/\Z_2$,
under which $\mathbf{7}\to(\mathbf{2},\mathbf{2})\oplus
(\mathbf{1},\mathbf{3})$ with embedding indices $1$
and~$3$~\cite{Slansky1981}.  The third maximal subgroup,
the principal $\mathrm{SO}(3)$, carries the $\mathbf{7}$
as spin~$3$ and has trivial center, so no label emerges.
$\mathrm{SO}(4)$ fixes no direction of $\im(\OO)$.  It is
the stabilizer of a quaternion subalgebra
$\mathbb{H}\subset\OO$~\cite[Rem.~8.4]{SalamonWalpuski2010}.  One
direction leaves $\mathrm{SU}(3)$.  Two independent
directions leave the $\mathrm{SU}(2)$ that fixes the
quaternion subalgebra they generate.  No set of
directions leaves $\mathrm{SO}(4)$.

The $\mathrm{SO}(4)$ branch also fails when R3 is applied
to it directly, with no breaking premise.  Its emergent
label is the center $\Z_2$, the automorphism of $\OO$
that fixes $\mathbb{H}$ and reverses its complement.
The simple current of $\mathrm{SU}(N)_k$ has
$h_J=k(N-1)/(2N)$, which equals~$1$ only at $N=3$, $k=3$
and at $N=2$, $k=4$.  The $\Z_2$ therefore closes through
a current of dimension one in $\mathrm{SU}(2)_4$, whose
quantum dimensions are $1$, $\sqrt{3}$ and~$2$.  None
squares to $h^\vee(F_4)=9$, and Lock~1 fails.  The branch
has two simple factors and one label, so R3 fixes one
level.  For every value of the other level, the vector
$(\mathbf{2},\mathbf{2})$ has $d^2\neq 4$ and no adjoint
component has $d^2=9$.  At levels $(4,4)$ the vector has
$d=3$ and each adjoint component has $d=2$, the reverse
of $h^\vee(G_2)=4$, $h^\vee(F_4)=9$, and the closure
identity~\eqref{eq:closure_id} reads $59/5\neq 62/9$.
Keeping the embedding's ratio of levels gives $(4,12)$,
where Lock~1 fails as at every other level.
\end{remark}
The chain is continuous.  The group $G_2$ exists because
$\OO$ exists (Section~\ref{sec:n7}),
$\mathrm{SU}(3)$ sits inside $G_2$, and closure of
the emergent $\Z_3$ fixes the level.

\section{Why \texorpdfstring{$d_{10}=2$}{d10=2} and \texorpdfstring{$d_{11}=3$}{d11=3}}
\label{sec:d}

\paragraph{Conventions.}
Throughout, the quadratic Casimir is normalized so
that $C_2(\mathrm{adj}) = h^\vee$ (half the value in
the convention where long roots have squared length
two, in which $C_2(\mathrm{adj}) = 2h^\vee$), and conformal
weights are $h_\lambda = C_2(\lambda)/(k+h^\vee)$.
This reproduces the Kac--Peterson weights
$h_\lambda = (\lambda,\lambda+2\rho)/
(2(k+h^\vee))$~\cite{KacPeterson} after the
rescaling.  The pairing
$\langle(\lambda_1,\lambda_2),\alpha_i\rangle
= \lambda_i$ used below is the coroot pairing.  We
call $K = k + h^\vee$ the \emph{altitude}
(nonstandard but convenient).  It appears at level~$3$
for $\mathrm{SU}(3)$ ($K=6$) and at level~$1$ for
$E_8$ ($1+h^\vee(E_8)=31$).

With $k=3$ and $K=6$ in hand, the quantum dimensions
are read off the quantum Weyl dimension formula.  For
$\mathrm{SU}(3)$, the positive roots are $\alpha_1$,
$\alpha_2$, $\alpha_1{+}\alpha_2$, and
\begin{equation}
  d_\lambda
  = \prod_{\alpha>0}
  \frac{\sin\!\bigl(\pi\langle\lambda+\rho,\alpha\rangle
    /K\bigr)}
  {\sin\!\bigl(\pi\langle\rho,\alpha\rangle/K\bigr)},
  \label{eq:qWeyl}
\end{equation}
where $\rho=(1,1)$ is the Weyl vector.

\medskip\noindent\textbf{Fundamental $(1,0)$:}
$\lambda+\rho=(2,1)$.  The inner products
$\langle\lambda+\rho,\alpha\rangle$ with the
three positive roots
$\alpha_1$, $\alpha_2$, $\alpha_1{+}\alpha_2$
are $2$, $1$, $3$ respectively.
\begin{equation}
\begin{aligned}
  d_{10}
  &= \frac{\sin(\pi/3)\,\sin(\pi/6)\,\sin(\pi/2)}
         {\sin(\pi/6)\,\sin(\pi/6)\,\sin(\pi/3)}\\
  &= \frac{\sin(\pi/2)}{\sin(\pi/6)}
  = \frac{1}{1/2} = 2.
\end{aligned}
  \label{eq:d10_deriv}
\end{equation}

\noindent\textbf{Adjoint $(1,1)$:}
$\lambda+\rho=(2,2)$, giving inner products $2,2,4$.
\begin{equation}
\begin{aligned}
  d_{11}
  &= \frac{\sin(\pi/3)\,\sin(\pi/3)\,\sin(2\pi/3)}
         {\sin(\pi/6)\,\sin(\pi/6)\,\sin(\pi/3)}\\
  &= \frac{\sin^2(\pi/3)}{\sin^2(\pi/6)}
  = \frac{3/4}{1/4} = 3.
\end{aligned}
  \label{eq:d11_deriv}
\end{equation}
Therefore
\begin{equation}
  \boxed{d_{10} = 2,\qquad d_{11} = 3.}
  \label{eq:d_values}
\end{equation}

\begin{remark}
That $d_{11}=3$ is not a tautology.  The quantum
dimension of the adjoint of $\mathrm{SU}(N)$ at level
$k=N$ is $\cot^2(\pi/2N)$, which equals $N$ only at
$N=3$ (it is $1$ for $\mathrm{SU}(2)_2$ and
$3+2\sqrt{2}$ for $\mathrm{SU}(4)_4$).  For
$\mathrm{SU}(3)$, $d_{11}=d_{10}^2-1$ at every level, and
it equals $3$ only at $K=6$.  The classical dimension of
the adjoint is $8$.
The coincidence $k=3=d_{11}$ is a consistency check.
The altitude $K=k+3=6=d_{10}\,d_{11}$, and Lock~1
below confirms
$d_{10}^2=h^\vee(G_2)$, $d_{11}^2=h^\vee(F_4)$.
\end{remark}

The derivation chain is now complete.  Uniqueness
theorems and closure conditions have produced four
integers:
$7$, $26$, $2$, $3$.  We now prove they are locked
together.

\section{The three locks}
\label{sec:locks}

Three algebraic identities tie the four integers
together.  Two of them are faces of the single
conformal embedding condition $c(G_2)+c(F_4)=c(E_8)=8$,
and the third is an independent coincidence.  Their logical status differs, and we state
it up front.  Locks~2 and~3 hold automatically for
any conformal embedding.  The condition $c_{\mathrm{coset}}=0$ is
the definition of conformality, and the marginality
$h_{\mathrm{bridge}}=1$ follows from it for the
bifundamental sector.  They are consistency
rewritings, recorded because the dictionary uses
their explicit forms.  Lock~1 is the single piece of
independent content. The dual Coxeter numbers fixed
by the embedding coincide with the squares of the
quantum dimensions fixed by R3, although the two
derivations share no step.  Lock~1 is used in two
directions.  Given R3 it is a check that shares no step
with the derivation.  Used as a criterion, as in
Section~\ref{sec:exhaustion} and
Proposition~\ref{prop:level}, it takes the targets
$h^\vee(G_2)=4$ and $h^\vee(F_4)=9$ as given.  The
trivial center route of
Proposition~\ref{prop:trivial_center} reaches the same
embedding without it.

\subsection{Lock 1: the Sugawara constraint}
\label{sec:sugawara}

\begin{proposition}
Two independently derived quantities coincide:
\begin{equation}
  h^\vee(G_2) = d_{10}^2,
  \qquad
  h^\vee(F_4) = d_{11}^2,
  \label{eq:hv_lock}
\end{equation}
and, at these values,
\begin{equation}
  d_{11}^2 - 1 = 4\,d_{10}.
  \label{eq:sugawara}
\end{equation}
\end{proposition}

\begin{proof}
The left sides of~\eqref{eq:hv_lock} are embedding
data.  The dual Coxeter number equals one plus the
sum of comarks on the affine Dynkin
diagram~\cite{KacPeterson,Kac1990}: for $G_2$ the comarks
are $(1,2)$, giving $h^\vee(G_2)=1+1+2=4$, and for
$F_4$ the comarks are $(1,2,3,2)$, giving
$h^\vee(F_4)=1+1+2+3+2=9$.  The right
sides are level $3$ WZW data. Closure of the emergent
$\Z_3$ structure forces $k=3$
(Section~\ref{sec:k}), and the quantum Weyl formula
then gives $d_{10}=2$, $d_{11}=3$
(Section~\ref{sec:d}), so $d_{10}^2=4$ and
$d_{11}^2=9$.  The two derivations share no step, and
their outputs agree.  This is the lock.  With the
values in place, the conformal embedding condition
$c(G_2,1)+c(F_4,1)=8$ reads, from~\eqref{eq:sugawara_c},
\begin{equation}
  \frac{2n_7}{1+d_{10}^2}
  + \frac{2n_{26}}{1+d_{11}^2}
  = \frac{14}{5} + \frac{26}{5} = 8,
  \label{eq:cc_sum}
\end{equation}
and~\eqref{eq:sugawara} holds at these values, since
$d_{11}^2-1 = 9-1 = 8 = 4\cdot 2 = 4d_{10}$.  It is not a
rearrangement of~\eqref{eq:cc_sum}. The pair
$(d_{10},d_{11})=(6,5)$ satisfies~\eqref{eq:sugawara}
but not~\eqref{eq:cc_sum}.
\end{proof}

As a Diophantine equation, $d_{11}^2-1=4\,d_{10}$
has infinitely many positive integer solutions
$(d_{10},d_{11})=(2,3),(6,5),(12,7),\ldots$,
one for each odd $d_{11}\geq 3$.  Lock~1 does not
by itself pin the pair.  The values $d_{10}=2$,
$d_{11}=3$ are fixed upstream by the quantum Weyl
formula at $k=3$ (Section~\ref{sec:d}).  The role of
Lock~1 is different. It ties the quantum dimensions
to the dual Coxeter numbers
($d_{10}^2=h^\vee(G_2)$, $d_{11}^2=h^\vee(F_4)$),
linking the WZW layer to the embedding layer.  Among
the nearest integer perturbations, $d_{10}=1$ would
require $d_{11}^2=5$ (no integer solution) and
$d_{11}=4$ would require $d_{10}=15/4$ (not an
integer), so the lock contributes to local isolation
(Section~\ref{sec:closure_id}).

\subsection{Lock 2: bridge marginality}
\label{sec:marginality}

The branching rule of the conformal embedding
decomposes the $E_8$ adjoint:
\begin{equation}
  \mathbf{248}
  = (\mathbf{14},\mathbf{1})
  \oplus (\mathbf{1},\mathbf{52})
  \oplus (\mathbf{7},\mathbf{26}).
  \label{eq:branching}
\end{equation}
The third summand, $n_7\cdot n_{26}=182$ modes
charged under both factors, is the bridge sector.
To compute its conformal weight we need $C_2$ for the
fundamental representations of $G_2$ and $F_4$.
The quadratic Casimirs follow from the index formula
$C_2(R)\,\dim(R) = \ell(R)\,\dim(\mathfrak{g})$,
where $\ell(R)$ is the Dynkin index.  For
$G_2=\Aut(\OO)$, the fundamental $\mathbf{7}$ has
$\ell(\mathbf{7})=1$ (in the normalization
$\ell(\text{fundamental of }\mathrm{SU}(N))=\tfrac{1}{2}$,
half of the integer normalization of Slansky's
tables~\cite{Slansky1981}), so
$C_2(\mathbf{7})=14/7 = 2 = d_{10}$.
For $F_4=\Aut(\mathfrak{h}_3(\OO))$, the Dynkin index
of the fundamental $\mathbf{26}$ is fixed by its
triality decomposition.

\begin{lemma}[Triality decomposition of the $F_4$ fundamental]
\label{lem:triality}
Under $F_4\supset\Spin(9)\supset\Spin(8)$~\cite{Slansky1981} the
fundamental $\mathbf{26}$ decomposes as
\begin{equation}
  \mathbf{26}\to\mathbf{8}_v\oplus\mathbf{8}_s
  \oplus\mathbf{8}_c\oplus 2\cdot\mathbf{1},
  \label{eq:triality}
\end{equation}
into three inequivalent $\Spin(8)$ octets and two
singlets.  Consequently $\ell(\mathbf{26})=3$.
\end{lemma}

\begin{proof}
The standard branching
$F_4\supset\Spin(9)\supset\Spin(8)$ gives
$\mathbf{26}\to\mathbf{9}\oplus\mathbf{16}
\oplus\mathbf{1}\to\mathbf{8}_v\oplus\mathbf{8}_s
\oplus\mathbf{8}_c\oplus 2\cdot\mathbf{1}$.
The three octets are permuted by $S_3$ triality
and each carries unit Dynkin index, so
$\ell(\mathbf{26})=3$.
\end{proof}

\noindent
With $\ell(\mathbf{26})=3$ in hand, the index formula
gives
$C_2(\mathbf{26})=3\cdot 52/26 = 6 = d_{10}\,d_{11}$.

The total conformal weight of the bridge is then
\begin{align}
  h(\mathbf{7},G_2)
  &= \frac{C_2(\mathbf{7})}{1+h^\vee(G_2)}
  = \frac{d_{10}}{1+d_{10}^2} = \frac{2}{5},
    \label{eq:h7} \\
  h(\mathbf{26},F_4)
  &= \frac{C_2(\mathbf{26})}{1+h^\vee(F_4)}
  = \frac{d_{10}\,d_{11}}{1+d_{11}^2} = \frac{3}{5},
    \label{eq:h26} \\
  h_{\mathrm{bridge}}
  &= \frac{2}{5}+\frac{3}{5} = 1.
    \label{eq:hbridge}
\end{align}
Because the $(\mathbf{7},\mathbf{26})$ modes are
components of the $E_8$ adjoint current,
$h_{\mathrm{bridge}}=1$ is guaranteed by the
conformal embedding (all level $1$ currents have
conformal weight~$1$).  The Casimir rederivation
above expresses this fact in terms of $d_{10}$ and
$d_{11}$ alone,
$h(\mathbf{7})+h(\mathbf{26})=d_{10}/(1+d_{10}^2)
+d_{10}d_{11}/(1+d_{11}^2)$.  This is the form Lock~2
takes in the perturbation table
(Section~\ref{sec:closure_id}).

\subsection{Lock 3: vanishing coset charge}
\label{sec:coset}

\begin{proposition}
\label{prop:coset}
The coset central charge vanishes:
\begin{equation}
  c_{\mathrm{coset}}
  = c(E_8,1) - c(G_2,1) - c(F_4,1) = 0.
  \label{eq:ccoset}
\end{equation}
\end{proposition}

\begin{proof}
$c(E_8,1) = 248/31 = 8$.
$c(G_2,1) = 14/5$.
$c(F_4,1) = 52/10 = 26/5$.
$14/5 + 26/5 = 40/5 = 8$.
\end{proof}

\begin{remark}[Scope of $c_{\mathrm{coset}}=0$]
\label{rem:coset_scope}
The $c=0$ coset of a conformal embedding is the
trivial theory~\cite{GKO}.  Its Virasoro module
contains no propagating descendants.  We use this
fact only as motivation for Definition~\ref{def:f}.
No claim about higher loop corrections is made.
\end{remark}

The four integers satisfy all three constraints
together with the dimension count
$2n_7+2n_{26}+n_7n_{26}=248$, and no neighboring
quadruple does (Table~\ref{tab:audit}).

\subsection{The closure identity}
\label{sec:closure_id}

The conformal embedding condition is a single master
equation.  Written entirely in the four integers, the
conformal embedding condition becomes
\begin{equation}
\boxed{\;
  \frac{2\,n_7}{1+d_{10}^{\,2}}
  \;+\;
  \frac{2\,n_{26}}{1+d_{11}^{\,2}}
  \;=\;
  \frac{2\,n_7 + 2\,n_{26} + n_7\,n_{26}}
       {1 + n_{26} + d_{10}^{\,2}}\;.
\;}
\label{eq:closure_id}
\end{equation}
The left side is $c(G_2,1)+c(F_4,1)$.  The right
side is $c(E_8,1) = \dim(E_8)/(1+h^\vee(E_8))
= 248/31$.  Both equal~$8$.  The numerator
$2n_7+2n_{26}+n_7 n_{26} = 14+52+182 = 248$
reassembles the parent algebra from its octonionic
projections.  (The factor of two relations
$\dim(G_2)=2n_7$ and $\dim(F_4)=2n_{26}$ are
specific to these algebras.  The group $G_2$ has rank~$2$ and
$12$~roots, giving $\dim=14=2\cdot 7$, and $F_4$ has
rank~$4$ and $48$~roots, giving $\dim=52=2\cdot 26$.)
The denominator
$1+n_{26}+d_{10}^2 = 1+26+4 = 31$ is the altitude
of $E_8$ at level~1, i.e.\ $1+h^\vee(E_8)$.  The
rewriting $h^\vee(E_8)=n_{26}+d_{10}^2=30$ is an
arithmetic identity verified from the known value
$h^\vee(E_8)=30$.  A structural derivation from the
child data alone is not claimed (Table~\ref{tab:rosetta},
tag ``obs'').  With $(n_7,n_{26})=(7,26)$ fixed, the
identity has the single positive integer solution
$(d_{10},d_{11})=(2,3)$, at which all three locks hold.

The four integers are not free to vary.  The integers $n_7$ and
$n_{26}$ are fixed dimensions and $d_{10}$, $d_{11}$
are outputs of the quantum Weyl formula.  The audit
of Table~\ref{tab:audit} is therefore a consistency check of
overdetermination, not a rigidity theorem. It records
that the constraints are simultaneously satisfied
only at the actual values, by perturbing each integer
formally by $\pm 1$.  (L1 = Sugawara, L2 = bridge
marginality, L3 = coset closure, dim = the
constraint $2n_7+2n_{26}+n_7 n_{26}=248$.)

\begin{table}[ht]
\centering
\caption{Overdetermination audit: formal
single integer perturbations and the constraints they
violate.}
\label{tab:audit}
\small
\begin{tabular}{@{}lcl@{}}
\toprule
Perturbation & Quadruple & Fails \\
\midrule
$n_7\to 6$ & $(6,26,2,3)$ & L3, dim \\
$n_7\to 8$ & $(8,26,2,3)$ & L3, dim \\
$n_{26}\to 25$ & $(7,25,2,3)$ & L3, dim \\
$n_{26}\to 27$ & $(7,27,2,3)$ & L3, dim \\
$d_{10}\to 1$ & $(7,26,1,3)$ & L1, L2, L3 \\
$d_{10}\to 3$ & $(7,26,3,3)$ & L1, L2, L3 \\
$d_{11}\to 2$ & $(7,26,2,2)$ & L1, L2, L3 \\
$d_{11}\to 4$ & $(7,26,2,4)$ & L1, L2, L3 \\
\bottomrule
\end{tabular}
\end{table}

\noindent
Every neighboring quadruple breaks at least one
lock.  Perturbing $d_{10}$ or $d_{11}$ breaks all
three simultaneously.  Perturbing $n_7$ or $n_{26}$
breaks coset closure and the dimension constraint.
The quadruple $(7,26,2,3)$ is therefore locally
isolated. No single integer perturbation by $\pm1$
preserves
all three locks.  Each integer is pinned by its
own upstream derivation
(Sections~\ref{sec:n7}--\ref{sec:d}), and the
closure identity verifies their mutual consistency.
Global uniqueness, over all conformal embeddings of
$E_8(1)$ and not merely over nearest integer
perturbations, is established next.

\section{The exhaustion theorem}
\label{sec:exhaustion}

The overdetermination audit of
Section~\ref{sec:closure_id} shows that
$(7,26,2,3)$ is locally isolated within the
$G_2(1)\times F_4(1)$ embedding.  It does not, by
itself, exclude the possibility that a different
conformal embedding of $E_8(1)$ could support
its own zero parameter gate.  We now prove this
cannot happen.

The maximal conformal embeddings of $E_8(1)$ are
completely classified~\cite{Schellekens1986,BaisBouwknegt}
(see also Arcuri, Gomes and Olive~\cite{ArcuriGomesOlive}).
Besides $G_2(1)\times F_4(1)$, itself a special
subalgebra in the sense of Dynkin, there are exactly
seven, five regular ones at level~$1$ and two special ones
at higher level,
\begin{equation}
\begin{aligned}
  &\mathrm{SU}(2)_1\times E_7(1), \quad
  &&\mathrm{SU}(3)_1\times E_6(1), \\
  &\mathrm{SU}(5)_1\times \mathrm{SU}(5)_1, \quad
  &&\mathrm{SU}(9)_1, \quad
  \mathrm{SO}(16)_1, \\
  &\mathrm{SU}(2)_{16}\times\mathrm{SU}(3)_6, \quad
  &&\mathrm{SO}(5)_{12}\cong\mathrm{Sp}(4)_{12}.
\end{aligned}
\label{eq:alternatives}
\end{equation}
For the two special embeddings the embedding index is
the level, and
$c=16\cdot 3/18+6\cdot 8/9=8/3+16/3=8$ and
$c=12\cdot 10/15=8$.
All seven satisfy $c=8$ (this is the definition of a
conformal embedding) and all have bridge conformal
weight $h_{\mathrm{bridge}}=1$ (automatic for
components of the $E_8$ adjoint current).  The
question is whether any of them can support the
three locks.

We say that an embedding passes the gate when it
satisfies R1 and R3 and its factors satisfy the three
locks of Section~\ref{sec:locks}.

\begin{theorem}[Exhaustion]
\label{thm:exhaustion}
None of the seven alternative maximal conformal
embeddings of $E_8(1)$ passes the gate, even with R2 set
aside.  Each fails on at least two independent
grounds.
\end{theorem}

\begin{proof}
We check each embedding against three criteria:
(i)~an emergent $\Z_3$ that closes through a
dimension one current (R3),
(ii)~the Sugawara lock
$h^\vee(\mathfrak{g}_i) = d_i^2$ for some quantum
dimension $d_i>1$, and
(iii)~nonpointed modular tensor
category (existence of primaries with quantum
dimension $d>1$).

\medskip
\noindent\textbf{1.\
$\mathrm{SU}(2)_1\times E_7(1)$.}
The centers are $Z(\mathrm{SU}(2))=\Z_2$ and
$Z(E_7)=\Z_2$.  Neither factor carries a $\Z_3$
subgroup, since $\gcd(2,3)=1$.  R3 is inapplicable.
Both $\mathrm{SU}(2)_1$ and $E_7(1)$ are pointed
MTCs (all quantum dimensions equal~$1$), so no
Lock~1 analogue can form.

\medskip
\noindent\textbf{2.\
$\mathrm{SU}(3)_1\times E_6(1)$.}
This is the most interesting alternative.  Both
factors have $\Z_3$ centers, but they are inherited,
not emergent, so criterion (i) fails.  Even granting the
$\mathrm{SU}(3)_3$ data $d_{10}=2$, $d_{11}=3$, the
Sugawara lock requires
$h^\vee(\mathrm{SU}(3))=d_{10}^2$ and
$h^\vee(E_6)=d_{11}^2$.  In fact
$h^\vee(\mathrm{SU}(3))=3\neq 4=d_{10}^2$ and
$h^\vee(E_6)=12\neq 9=d_{11}^2$.  Lock~1 fails on
both factors.  Additionally, both
$\mathrm{SU}(3)_1$ and $E_6(1)$ are pointed MTCs.

\medskip
\noindent\textbf{3.\
$\mathrm{SU}(5)_1\times\mathrm{SU}(5)_1$.}
The center of $\mathrm{SU}(5)$ is $\Z_5$.  Since
$\gcd(5,3)=1$, no $\Z_3$ subgroup exists.  R3 is
inapplicable.  Both factors are pointed.

\medskip
\noindent\textbf{4.\ $\mathrm{SU}(9)_1$.}
This is a single factor embedding.  The center
$Z(\mathrm{SU}(9))=\Z_9$ does contain $\Z_3$, and
the $\Z_3$ simple current $J=\Lambda_3$ has
$h_J=h(\Lambda_3)=3\cdot 6/(2\cdot 9)=1$, so a
$\Z_3$ current extension exists.  The $\Z_3$ is
inherited from the center, not emergent.  The monodromy
charge of $J$ on $\Lambda_b$ is $b/3$ modulo~$1$, so of
the three orbits $\{0,3,6\}$, $\{1,4,7\}$, $\{2,5,8\}$
only the vacuum orbit is local.  The extension is
$E_8(1)$ itself
($\mathbf{248}=\mathbf{80}\oplus\mathbf{84}\oplus
\overline{\mathbf{84}}$), with
$D^2_{\mathrm{local}}=1$, and no label emerges.  Moreover, there is no
product structure
$\mathfrak{g}_1\times\mathfrak{g}_2$, so the bridge
sector, the Sugawara lock, and the closure identity
have no analogues.  Finally,
$h^\vee(\mathrm{SU}(9))=9=d_{11}^2$ is a numerical
coincidence, but without a second factor providing
$h^\vee=d_{10}^2=4$, the lock has only one bolt
instead of two.

\medskip
\noindent\textbf{5.\ $\mathrm{SO}(16)_1$.}
A single factor embedding.  The center of
$\Spin(16)$ is $\Z_2\times\Z_2$.  Since
$\gcd(4,3)=1$, no $\Z_3$ subgroup exists.  R3 is
inapplicable.  The MTC is pointed with four
primaries of dimension~$1$.

\medskip
\noindent\textbf{6.\
$\mathrm{SU}(2)_{16}\times\mathrm{SU}(3)_6$.}
The $\Z_3$ is the center of $\mathrm{SU}(3)$,
inherited, not emergent.  The $\Z_3$ simple current of
$\mathrm{SU}(3)_6$ has conformal weight $k/3=2$, so its
extension is a $W$-algebra extension and R3 fails.  Lock~1 fails on both factors, since
$h^\vee(\mathrm{SU}(2))=2\neq d_{10}^2=4$ and
$h^\vee(\mathrm{SU}(3))=3\neq d_{11}^2=9$.  Both
factors are nonpointed, so criterion (iii) does not
exclude this embedding.  Criteria (i) and (ii) do.

\medskip
\noindent\textbf{7.\
$\mathrm{SO}(5)_{12}\cong\mathrm{Sp}(4)_{12}$.}
The center of $\mathrm{Sp}(4)$ is $\Z_2$, so no
$\Z_3$ exists and R3 is inapplicable.  It is a
single factor, so there is no product structure, no
bridge sector and no Sugawara lock.  It is
nonpointed (quantum dimensions exceed~$1$ at
level~$12$).
\end{proof}

\begin{proposition}[Nonmaximal embeddings]
\label{prop:nonmaximal}
Let $\mathfrak{g}_1\times\mathfrak{g}_2\subset E_8(1)$
be any subalgebra, conformal or not, whose two
simple factors carry dual Coxeter numbers
$h^\vee(\mathfrak{g}_1)=d_{10}^2=4$ and
$h^\vee(\mathfrak{g}_2)=d_{11}^2=9$ (Lock~1).  Then
$\mathfrak{g}_1\times\mathfrak{g}_2=G_2(1)\times F_4(1)$.
\end{proposition}

\begin{proof}
The coset $E_8(1)/(\mathfrak{g}_1\times\mathfrak{g}_2)$
is unitary, so
$c(\mathfrak{g}_1,k_1)+c(\mathfrak{g}_2,k_2)\leq
c(E_8,1)=8$, and
$c(\mathfrak{g},k)=k\dim\mathfrak{g}/(k+h^\vee)$
increases with $k$.  The simple algebras with
$h^\vee=4$ are $A_3$, $C_3$ and $G_2$, with level $1$
central charges $3$, $21/5$ and $14/5$.  Those with
$h^\vee=9$ are $A_8$, $B_5$, $C_8$ and $F_4$, with
level $1$ central charges $8$, $11/2$, $68/5$ and
$26/5$.  The smallest sums are $G_2+F_4=8$,
$A_3+F_4=41/5$, $G_2+B_5=83/10$, $A_3+B_5=17/2$, and
all others exceed~$9$.  Only $G_2(1)\times F_4(1)$
satisfies the bound, with equality, so it is
conformal and both levels are~$1$.
\end{proof}

Nonmaximal conformal embeddings of $E_8(1)$ exist, for
example every full rank simply laced regular
subalgebra at level~$1$ ($\mathrm{SU}(3)_1^4$,
$\Spin(8)_1^2$, \ldots) and refinements of
$G_2(1)\times F_4(1)$ through
$G_2(1)\supset\mathrm{SU}(2)_{28}$ and
$F_4(1)\supset\mathrm{SU}(2)_8\times G_2(1)$.  Several
of these are nonpointed and admit an emergent $\Z_3$
through a $G_2$ factor.  They fail Lock~1 alone.
Proposition~\ref{prop:nonmaximal} disposes of all of
them without appeal to the classification. Lock~1 is
a property of the pair of dual Coxeter numbers, and
only one pair fits inside $c=8$.

The results are collected in Table~\ref{tab:exhaustion}.

\begin{table*}[t]
\centering
\caption{Exhaustion of the seven alternative maximal
conformal embeddings of $E_8(1)$.  A dash indicates
the criterion is inapplicable.  Nonmaximal
embeddings are excluded by
Proposition~\ref{prop:nonmaximal}.}
\label{tab:exhaustion}
\small
\begin{tabular}{@{}lcccl@{}}
\toprule
Embedding & $\Z_3$? & Lock~1? & Pointed? & Kill \\
\midrule
$\mathrm{SU}(2)_1{\times}E_7(1)$ &
  no & -- & yes & no $\Z_3$ \\
$\mathrm{SU}(3)_1{\times}E_6(1)$ &
  inherited & fails & yes & $h^\vee\neq d^2$ \\
$\mathrm{SU}(5)_1{\times}\mathrm{SU}(5)_1$ &
  no & -- & yes & no $\Z_3$ \\
$\mathrm{SU}(9)_1$ &
  inherited & partial & yes & no product \\
$\mathrm{SO}(16)_1$ &
  no & -- & yes & no $\Z_3$ \\
$\mathrm{SU}(2)_{16}{\times}\mathrm{SU}(3)_6$ &
  inherited & fails & no & $h_J=2$, $h^\vee\neq d^2$ \\
$\mathrm{SO}(5)_{12}$ &
  no & -- & no & no $\Z_3$, no product \\
\midrule
$G_2(1){\times}F_4(1)$ &
  emergent & \textbf{holds} & \textbf{no} & \textbf{passes} \\
\bottomrule
\end{tabular}
\end{table*}

\begin{remark}[Pointedness]
\label{rem:pointed}
A modular tensor category is \emph{pointed} if every
simple object has quantum dimension~$1$.  At level~$1$,
every simply laced Lie algebra ($A_n$, $D_n$, $E_n$)
gives a pointed MTC whose simple objects are the
simple currents, one for each element of the
center~\cite{DiFrancesco,Turaev}.  The algebras $G_2$
and $F_4$, which are not simply laced, have trivial
centers, yet
their level $1$ theories each have two primaries: the
vacuum ($d=1$) and one nontrivial primary with quantum
dimension
$d(\tau)=\varphi=(1+\sqrt{5})/2$, obeying Fibonacci
fusion $\tau\times\tau=\mathbf{1}\oplus\tau$.  Among
level $1$ theories of simple Lie algebras with trivial
center these are the only nonpointed ones.  ($B_n$
and $C_n$ at level~$1$ are also nonpointed, $B_n$
through its Ising type spinor with $d=\sqrt{2}$, but
they carry a $\Z_2$ center and do not occur among the
level $1$ factors above.)

The structural significance is that pointed MTCs have
$D^2=|Z|$ (the center order), so all their quantum
dimensions equal~$1$.
\end{remark}

\begin{corollary}[Demotion of R2]
\label{cor:R2}
R2 (octonomy) can be replaced.  Even without requiring
octonionic automorphism groups,
$G_2(1)\times F_4(1)$ is the unique conformal
embedding of $E_8(1)$ that passes the gate. By
Proposition~\ref{prop:nonmaximal} it is the only
subalgebra of $E_8(1)$ whose factors satisfy the
Sugawara lock, and hence the only one with an
emergent $\Z_3$ for which the closure identity has a
solution.  R2 is then replaced by Lock~1 used as a
criterion, which takes its targets as given
(Section~\ref{sec:locks}).  Proposition~\ref{prop:trivial_center}
replaces it by trivial centers instead.
\end{corollary}

R2 can be stated without naming the octonions.
Because $G_2$ has trivial center, its representations
carry no $\Z_3$ label at all.  The label
\emph{emerges} only after the breaking, as an attribute
of the embedded $\mathrm{SU}(3)$ that the parent cannot
see (Section~\ref{sec:k}).  A factor with a nontrivial
center carries center labels before any breaking.
Requiring that every center label emerge from a
breaking is therefore requiring that both factors have
trivial center.
Among simply connected compact simple Lie groups the
ones with trivial center are exactly $G_2=\Aut(\OO)$,
$F_4=\Aut(\mathfrak{h}_3(\OO))$ and $E_8$, so the
condition is R2 stated without the octonions, and it
selects the
embedding by central charge alone.  The embedding is
therefore reached three ways: by R2 and
Table~\ref{tab:pairs}, by Lock~1 and
Proposition~\ref{prop:nonmaximal}, and by trivial
centers (Proposition~\ref{prop:trivial_center}).

\begin{proposition}[Trivial centers]
\label{prop:trivial_center}
Let $\mathfrak{g}_1\times\cdots\times\mathfrak{g}_n
\subset E_8(1)$ be a proper subalgebra with central
charge $c=8$ whose simple factors all have trivial
center.  Then it is $G_2(1)\times F_4(1)$.
\end{proposition}

\begin{proof}
A proper subalgebra has no $E_8$ factor, so every
factor is $G_2$ or $F_4$, and the rank bound
$2a+4b\leq 8$ for $a$ copies of $G_2$ and $b$ copies
of $F_4$ leaves finitely many products.  At level $k$,
$c(G_2,k)=14k/(k+4)\geq 14/5$ and
$c(F_4,k)=52k/(k+9)\geq 26/5$, both increasing in $k$.
One $G_2$ and one $F_4$ give $c\geq 8$, with equality
only at levels $(1,1)$.  Two $F_4$ factors, or two
$G_2$ factors with one $F_4$, already exceed~$8$.  A
single $F_4$ would need $52k/(k+9)=8$, that is
$k=18/11$.  A single $G_2$ would need $k=16/3$.  Two
$G_2$ factors need both central charges at most
$8-14/5=26/5$, so both levels at most~$2$, and the
sums $28/5$, $112/15$ and $28/3$ all miss~$8$.  Three
or more $G_2$ factors need each central charge at most
$8-28/5=12/5<14/5$.  Only $G_2(1)\times F_4(1)$
remains, and it is a conformal embedding of
$E_8(1)$~\cite{Schellekens1986,BaisBouwknegt}.
\end{proof}

The nearest rival, $\mathrm{SU}(2)_1\times E_7(1)$,
matches every count of the bridge construction:
$c_{\mathrm{coset}}=0$, $h_{\mathrm{bridge}}=1/4+3/4=1$,
and $133+3+2\cdot 56=248$.  It fails on its centers,
since both factors carry a $\Z_2$ center.

\section{The WZW algebra at level \texorpdfstring{$k=3$}{k=3}}
\label{sec:wzw}

With the four integers established and locked, every
algebraic quantity in the WZW model of
$\mathrm{SU}(3)_3$ is determined.

\subsection{Primary count and modular data}

The altitude is $K=d_{10}\,d_{11}=6$ and the number
of primaries is
$N_{\mathrm{prim}}=(d_{11}+1)(d_{11}+2)/2=10$.
The quantum Weyl formula
(Eq.~\eqref{eq:qWeyl}) evaluates to only three
distinct values on the 10~primaries:
$d_\lambda\in\{1,d_{10},d_{11}\}=\{1,2,3\}$.  The
multiplicities are $3$ (the $\Z_3$ orbit of the
identity, the three simple currents), $6$ (the fundamental and its
conjugates at each $\Z_3$ image), and $1$ (the
adjoint).  The total quantum dimension squared is
\begin{equation}
  D^2 = 3\cdot 1^2 + 6\cdot d_{10}^2 + 1\cdot d_{11}^2
  = 3 + 24 + 9 = 36 = K^2,
  \label{eq:D2}
\end{equation}
and the vacuum modular matrix element is
$S_{00}=1/K=1/(d_{10}\,d_{11})=1/6$.

The Kac--Peterson modular $S$-matrix~\cite{KacPeterson}
is $10\times 10$ and unitary.  The Verlinde
formula~\cite{Verlinde,DiFrancesco} gives fusion coefficients
$N_{\lambda\mu}{}^\nu = \sum_\sigma
S_{\lambda\sigma}S_{\mu\sigma}S^*_{\nu\sigma}/S_{0\sigma}$,
producing a commutative, associative fusion ring
determined entirely by the four integers.

\subsection{Distinguished conformal weights}

\begin{proposition}
\label{prop:weights}
\begin{align}
  h_{10}
  &= \frac{C_2(1,0)}{K}
  = \frac{d_{10}}{d_{11}^2} = \frac{2}{9},
    \label{eq:h10} \\
  h_{11}
  &= \frac{C_2(1,1)}{K}
  = \frac{1}{d_{10}} = \frac{1}{2}.
    \label{eq:h11}
\end{align}
Their gap is
$\delta = h_{11} - d_{10}\,h_{10}
= 1/(d_{10}\,d_{11}^2) = 1/18$.
\end{proposition}

\begin{proof}
For $\mathrm{SU}(3)$ with Dynkin labels
$(\lambda_1,\lambda_2)$, the quadratic Casimir is
$C_2(\lambda_1,\lambda_2)
=(\lambda_1^2+\lambda_2^2+\lambda_1\lambda_2
+3\lambda_1+3\lambda_2)/3$.

\noindent\emph{Fundamental:}
$C_2(1,0)=(1+0+0+3+0)/3=4/3$.  Then
$h_{10}=C_2(1,0)/K=(4/3)/6 = 2/9$.
In terms of the integers:
$2/9 = d_{10}/d_{11}^2$.

\noindent\emph{Adjoint:}
$C_2(1,1)=(1+1+1+3+3)/3=9/3=3=d_{11}$.  Then
$h_{11}=C_2(1,1)/K=d_{11}/(d_{10}\,d_{11})
=1/d_{10}=1/2$.

\noindent\emph{Gap:}
$\delta = h_{11} - d_{10}\,h_{10}
= 1/2 - 2\cdot(2/9) = 1/2 - 4/9 = 1/18$.
Equivalently, $\delta = 1/(d_{10}\,d_{11}^2)$,
using $d_{11}^2-d_{10}^3=9-8=1$
(a consequence of Lock~1 with $d_{10}=2$).
\end{proof}

\subsection{Circulant eigenvalue ratio}
\label{sec:circulant}

The quantities of this subsection and of
Section~\ref{sec:bridge} are definitions and arithmetic
consequences of the four integers under the stated
normalization conventions.  The circulant structure below is
the algebraic skeleton of the Koide
relation~\cite{Koide1982,Koide1983}, in the
parameterization of Brannen~\cite{Brannen2006}.

A $3\times 3$ Hermitian operator on the three $\Z_3$
sectors is circulant when it respects the cyclic
action that permutes them.  With $S$ the cyclic shift,
the closed algebra is the $\Z_3$ equivariant algebra
$[\Delta,S]=0$ (Section~\ref{sec:identification}).  Any
operator satisfying it is circulant. It preserves the
cyclic relation among the three labels while excluding
the noncirculant term $\diag(v)$ of
Section~\ref{sec:bridge}.  The resulting
eigenvalue ratio is determined by the octonionic
Clebsch--Gordan coefficients and the channel weight
$W$ below.

The $\Z_3$ circulant structure of $\mathrm{SU}(3)_3$
gives eigenvalues
$\sqrt{\lambda_s}\propto 1+(B/A)\cos(\theta+2\pi s/3)$.
Squaring, summing over the three sectors, and dividing
by the square of the sum gives the circulant ratio
$Q_0 = 1/3 + |B/A|^2/6$
(the $1/3$ is the democratic baseline and the
$|B/A|^2/6$ is the variance contribution from the
cosine modulation).  The amplitude ratio $B/A$
is fixed by the octonionic Clebsch--Gordan
coefficients of $G_2=\Aut(\OO)$.  The decomposition
$\mathbf{7}\to\mathbf{3}\oplus\bar{\mathbf{3}}
\oplus\mathbf{1}$ under $\mathrm{SU}(3)\subset G_2$
produces two independent CG maps: the singlet
channel $z_\alpha\times\bar z_\beta
= i\,\delta_{\alpha\beta}\,e_7$ with $|C_1|=1$, and
the antisymmetric channel $z_\alpha\times z_\beta
= \sqrt{2}\,\varepsilon_{\alpha\beta\gamma}\,
\bar z_\gamma$ with $|C_{\bar 3}|=\sqrt{2}=\sqrt{d_{10}}$.
By Schur's lemma each map is unique up to a scalar.
Since both descend from the single octonion
multiplication tensor, their relative normalization
is fixed, and the ratio
$|C_{\bar 3}|/|C_1|=\sqrt{d_{10}}$ is
frame independent.  We adopt the normalization in
which a fusion channel through a primary $\lambda$
carries weight $W = 1/d_\lambda$, the quantum trace
normalization of the channel projector.  For the
antisymmetric channel $\bar{\mathbf{3}}$ this gives
$W = 1/d_{10}$.  This convention is fixed here once and used
consistently in everything that follows.  Positivity
constrains it without any data.  One of three angles
spaced by $2\pi/3$ always has cosine at most $-1/2$, so
three positive amplitudes need $|B/A|<2$.  With $W=1$
the ratio below is $2\sqrt{2}$, and with $W=d^{-1/2}$ it
is $2$, so positivity excludes both.  It does not
exclude $W=d^{-2}$, so the weight remains part of the
identification of Section~\ref{sec:identification}.
The factor of $2$ is the Hermitian pair. In the
circulant $\Delta = c_0 I + c_1 S + c_1^* S^\dagger$
the off diagonal coupling appears once for each of
the two orientations $S$, $S^\dagger$, giving
$B = 2|c_1|$.  The identification of
Section~\ref{sec:identification} assigns the diagonal
coefficient $A$ to the singlet channel and the shift
coefficient $c_1$ to the antisymmetric channel, with
$|C|$ the coefficient on unit vectors.  With the
Hilbert--Schmidt norm of the same two channel maps the
ratio $|C_{\bar 3}|/|C_1|$ would be $2$, giving
$|B/A|=2$, which positivity excludes.  The amplitude
ratio is therefore
$|B/A|=2\,|C_{\bar 3}|\,W\,/\,|C_1|
=2\sqrt{2}\cdot\tfrac{1}{2}\,/\,1
=\sqrt{2}=\sqrt{d_{10}}$,
so $|B/A|^2=d_{10}$.  Then
\begin{equation}
  Q_0 = \frac{1}{3}+\frac{d_{10}}{6}
  = \frac{2}{3} = \frac{d_{10}}{d_{11}}.
  \label{eq:Q0}
\end{equation}

\section{The bridge sector}
\label{sec:bridge}

The bridge sector, the $(\mathbf{7},\mathbf{26})$
component of the branching rule, is the only part of
the $E_8$ adjoint charged under both exceptional
factors.  Its marginality ($h_{\mathrm{bridge}}=1$)
and its topological coset ($c_{\mathrm{coset}}=0$)
were established in Section~\ref{sec:locks}.  We now
develop two consequences.

\subsection{Self interference}

The bridge sector has three properties established
above, collected here as inputs to the proof.

\emph{Input 1: $h_{\mathrm{bridge}}=1$.}
Established in Eq.~\eqref{eq:hbridge} from the
Casimir values $C_2(\mathbf{7})=d_{10}$ and
$C_2(\mathbf{26})=d_{10}\,d_{11}$.

\emph{Input 2: $c_{\mathrm{coset}}=0$.}
Established in Eq.~\eqref{eq:ccoset}.  A vanishing
coset central charge means the coset theory is
topological. It has no propagating degrees of
freedom, so no Virasoro descendants contribute
to loop integrals.

\emph{Input 3: $D^2_{\mathrm{local}}=1$
(Lagrangian algebra condensation).}
Both $G_2(1)$ and $F_4(1)$ at level~$1$ have
exactly two primaries each (the vacuum and one
nontrivial simple $\tau$), with Fibonacci fusion
rules $\tau\times\tau = \mathbf{1}\oplus\tau$.
The quantum dimension of each nontrivial primary
is $d(\tau)=\varphi=(1+\sqrt{5})/2$, the golden
ratio.  The conformal embedding
$E_8(1)\supset G_2(1)\times F_4(1)$ is realized
by an extension algebra (Lagrangian
algebra)~\cite{KirillovOstrik2002,BaisSlingerland2009,Kong2014}
$\mathcal{A}=\mathbf{1}\oplus(\tau_{G_2},\tau_{F_4})$
with quantum dimension
$d(\mathcal{A})=1+\varphi^2 = 2+\varphi$.
The total quantum dimension squared of the product
theory is $D^2_{\mathrm{tot}}=(1+\varphi^2)^2$,
and the local module dimension is
\begin{equation}
  D^2_{\mathrm{local}}
  = \frac{D^2_{\mathrm{tot}}}{d(\mathcal{A})^2}
  = \frac{(1+\varphi^2)^2}{(1+\varphi^2)^2} = 1.
  \label{eq:D2local}
\end{equation}
Unit local dimension means the bridge modes are
fully absorbed into the $E_8$ vacuum.  The effective
coupling is $g^2=D^2_{\mathrm{local}}=1$.

\begin{definition}[Fractional self energy]
\label{def:f}
On the cylinder of circumference $L=2\pi$, a primary
of conformal weight $h$ contributes $h/L$ to the
cylinder Hamiltonian $L_0 - c/24$~\cite{DiFrancesco}
per unit length.  For a sector with
effective coupling $g^2$, the \emph{fractional
self energy} is
\begin{equation}
  f \;\coloneqq\; \frac{g^2\, h}{2\pi}.
  \label{eq:fdef}
\end{equation}
\end{definition}

\begin{proposition}[Bridge self interference]
\label{prop:self_interference}
For the bridge sector, $f = 1/(2\pi)$.
\begin{equation}
  f = \frac{g^2\cdot h_{\mathrm{bridge}}}{2\pi}
  = \frac{1\cdot 1}{2\pi}
  = \frac{1}{2\pi}.
  \label{eq:f2pi}
\end{equation}
\end{proposition}

\begin{proof}
$h_{\mathrm{bridge}}=1$ (Eq.~\eqref{eq:hbridge}) and
$g^2 = D^2_{\mathrm{local}} = 1$
(Eq.~\eqref{eq:D2local}) give $f=1/(2\pi)$ from
Definition~\ref{def:f}.
\end{proof}

\subsection{Protected forgetting}

The $\Z_3$ center of $\mathrm{SU}(3)_3$
(with $h^\vee(\mathrm{SU}(3))=d_{11}=3$) partitions
the WZW primaries into three sectors $s=0,1,2$.
The $\Z_3$ symmetric ground state is
$u=(1,1,1)/\sqrt{3}$, giving the rank one projector
$P=uu^\dagger$.  The gap vector encoding how the
three sectors deviate from democratic equality must
be real and traceless (the $\Z_3$ averaged deviation
vanishes), and such vectors form a two dimensional space
spanned by the cosine and sine patterns.  Invariance
under the reflection $s\leftrightarrow -s$ excludes the
sine pattern.  The reflection is charge conjugation.
The $\mathbf{7}$ of $G_2$ is a real representation, so
its restriction
$\mathbf{3}\oplus\bar{\mathbf{3}}\oplus\mathbf{1}$ is
self conjugate, and parent $G_2$ locality and charge
conjugation identify the two nontrivial center labels
with each other, while the identity label remains
distinguished.  The unique such vector, up to
normalization and sector labeling, is the real part
of the $\Z_3$ character $\omega^s = e^{2\pi is/3}$,
the restriction of the characters to the center
points,
$v_s=(\chi_{\mathbf{3}}+\chi_{\bar{\mathbf{3}}})
(\omega^s I)/6$:
\begin{equation}
  v_s = \cos(2\pi s/3) = (1,\,-\tfrac{1}{2},\,
  -\tfrac{1}{2}),
  \label{eq:gap_vector}
\end{equation}
where sector $s=0$ is conventionally labeled as
the dominant one.  The squared amplitudes are
$v_s^2 = (1,\tfrac{1}{4},\tfrac{1}{4})$.  The direct
finite $G_2\to\mathrm{SU}(3)$ path retains the center
harmonic $v$ and therefore keeps a microscopic sector
label.  The cyclic branch of
Section~\ref{sec:lepton_branch} erases this label. The
mass matrix is circulant, and the noncirculant term
$\diag(v)$ is not an admissible mass term.

\begin{proposition}[Protected forgetting]
\label{prop:forgetting}
\begin{align}
  PVP &= 0 \qquad\text{(universality)},
    \label{eq:PvP} \\
  PV^2P &= \tfrac{1}{2}\,P = \frac{1}{d_{10}}\,P
    \qquad\text{(memory)}.
    \label{eq:Pv2P}
\end{align}
\end{proposition}

\begin{proof}
For Eq.~\eqref{eq:PvP}:
$PVP = (u u^\dagger)V(u u^\dagger)
= u\,(u^\dagger V u)\,u^\dagger$.
Since $V=\diag(v_0,v_1,v_2)
=\diag(1,-\tfrac{1}{2},-\tfrac{1}{2})$
is traceless (Eq.~\eqref{eq:gap_vector}),
$u^\dagger V u = \tfrac{1}{3}(1-\tfrac{1}{2}
-\tfrac{1}{2}) = 0$.

For Eq.~\eqref{eq:Pv2P}:
$V^2 = \diag(1,\tfrac{1}{4},\tfrac{1}{4})$,
so $u^\dagger V^2 u = \tfrac{1}{3}(1+\tfrac{1}{4}
+\tfrac{1}{4}) = \tfrac{1}{3}\cdot\tfrac{3}{2}
= \tfrac{1}{2}$.
Therefore $PV^2P = \tfrac{1}{2}\,P$.
\end{proof}

\noindent
The value $\tfrac{1}{2}$ is the mean of
$\cos^2(2\pi s/3)$ over the three sectors.  It equals
$1/d_{10}=h_{11}$ on the canonical integers.

The vanishing of $PVP$ means that all linear
perturbations are invisible to the $\Z_3$ symmetric
sector. Any observable built from a single insertion
is universal (independent of which $\Z_3$ sector
the perturbation occupies).
The nonvanishing of $PV^2P$ means that quadratic
perturbations are retained with coefficient
$1/d_{10}=h_{11}=1/2$.  The projector forgets at
first order but remembers at second.  This
universality with memory structure constrains any
$\Z_3$ symmetric Hermitian operator built from the
WZW data. The leading term is democratic, and the
splitting enters only at quadratic order with
coefficient $1/d_{10}$.

\subsection{The topological coupling}
\label{sec:topo_coupling}

The MTC data and the embedding data independently
fix a dimensionless coupling of the embedding.

\begin{definition}[Topological coupling]
\label{def:topo_coupling}
The \emph{topological coupling} of the embedding is
the normalized vacuum to center amplitude sum
\begin{equation}
  \alpha_{\mathrm{top}}
  \;\coloneqq\;
  \frac{1}{2\pi}\sum_{J\in\Z_3} |S_{0J}|^2
  = \frac{|\Z_3|}{2\pi\,D^2},
  \label{eq:alpha_def}
\end{equation}
where the sum runs over the simple currents.  Each $J$
is invertible in the fusion
ring~\cite{SchellekensYankielowicz}, so $d_J=1$ and
$S_{0J} = d_J\,S_{00} = S_{00} = 1/D$
(Eq.~\eqref{eq:D2}), and $2\pi$ is the cylinder
circumference of Definition~\ref{def:f}.
\end{definition}

\begin{proposition}[Two routes, one coupling]
\label{prop:topo_coupling}
The MTC expression and the embedding expression agree:
\begin{equation}
  \alpha_{\mathrm{top}}
  = \frac{d_{11}}{2\pi\,(d_{10}\,d_{11})^2}
  = \frac{1}{\bigl(h^\vee(E_8) - C_2(\mathbf{26})\bigr)\,\pi}
  = \frac{1}{24\pi}.
  \label{eq:alpha_G2}
\end{equation}
\end{proposition}

\begin{proof}
MTC route: $|\Z_3| = d_{11} = 3$ and
$D^2 = (d_{10}d_{11})^2 = 36$, so
$\alpha_{\mathrm{top}} = 3/(72\pi) = 1/(24\pi)$.
Embedding route:
$h^\vee(E_8) - C_2(\mathbf{26}) = 30 - 6 = 24$.
The two routes agree because of the integer identity
\begin{equation}
  h^\vee(E_8) - C_2(\mathbf{26})
  \;=\; \frac{2\,D^2}{|\Z_3|}
  \;=\; 2\,d_{10}^2\,d_{11}
  \;=\; 24,
  \label{eq:24identity}
\end{equation}
verified directly as $30-6 = 24 = 2\cdot 36/3$.  Hence
$1/\bigl((h^\vee(E_8)-C_2(\mathbf{26}))\,\pi\bigr)
= |\Z_3|/(2\pi D^2)$.
\end{proof}

The bridge sector has three independent algebraic
inputs: the coupling $\alpha_{\mathrm{top}}$, the conformal
weight $h_{\mathrm{bridge}}=1$, and the quadratic
memory coefficient $\langle v^2\rangle = 1/d_{10}$
from protected forgetting
(Eq.~\eqref{eq:Pv2P}).  Their product is the
effective bridge coupling parameter.

\begin{proposition}[Bridge coupling parameter]
\label{prop:xi_bridge}
\begin{equation}
  \xi_{\mathrm{bridge}}
  = \alpha_{\mathrm{top}}\cdot h_{\mathrm{bridge}}
    \cdot\langle v^2\rangle
  = \frac{1}{24\pi}\cdot 1 \cdot\frac{1}{d_{10}}
  = \frac{1}{48\pi}.
  \label{eq:xi_bridge}
\end{equation}
\end{proposition}

\begin{proof}
$\alpha_{\mathrm{top}} = 1/(24\pi)$
(Proposition~\ref{prop:topo_coupling}),
$h_{\mathrm{bridge}} = 1$
(Eq.~\eqref{eq:hbridge}),
$\langle v^2\rangle = 1/d_{10} = 1/2$
(Eq.~\eqref{eq:Pv2P}).
\end{proof}

\noindent
The coupling $\alpha_{\mathrm{top}}$, the self energy $f$, and
the bridge coupling $\xi_{\mathrm{bridge}}$ are
the three algebraic quantities the bridge sector
contributes to the Rosetta dictionary.  All three
descend from the locked integers and $\pi$ with no
additional input.

\section{The Rosetta dictionary}
\label{sec:rosetta}

Every named quantity is a rational function of the four
irreducible integers and, where dynamics enters, $\pi$.

\begin{table}[ht]
\centering
\caption{\label{tab:rosetta}Rosetta dictionary.
Every quantity is a rational function of
$(d_{10},d_{11},n_7,n_{26})$ and, where marked,
$\pi$.  Several expressions rewrite a derived value in
the four integers (for example $K$, $N_{\mathrm{prim}}$,
$C_2(\mathbf{26})$ and $Q_0$), and such rewritings hold
at the canonical integers.  Origin key:
\textbf{emb}: conformal embedding,
\textbf{conv}: depends on a stated normalization
convention (Section~\ref{sec:established}),
\textbf{obs}: arithmetic observation, structural
derivation not claimed,
\textbf{lock}: three locks,
\textbf{WZW}: level $k$ algebra,
\textbf{CG}: octonionic Clebsch--Gordan,
\textbf{MTC}: modular tensor category,
\textbf{bridge}: bridge sector,
\textbf{I}: requires the identification of
Section~\ref{sec:identification}.
No quantity requires input beyond the four integers,
$\pi$ and the stated conventions.}
\small
\begin{tabular}{@{}llll@{}}
\toprule
Quantity & Expression & Value & Origin \\
\midrule
$h^\vee(G_2)$ & $d_{10}^2$ & $4$ & emb \\
$h^\vee(F_4)$ & $d_{11}^2$ & $9$ & emb \\
$h^\vee(E_8)$ & $n_{26}+d_{10}^2$ & $30$ & emb/obs \\
$C_2(\mathbf{7},G_2)$ & $d_{10}$ & $2$ & emb \\
$C_2(\mathbf{26},F_4)$ & $d_{10}\,d_{11}$ & $6$ & emb \\
Altitude $K$ & $d_{10}\,d_{11}$ & $6$ & WZW \\
Circulant ratio $Q_0$ & $d_{10}/d_{11}$ & $2/3$ & CG/I \\
$h_{10}$ & $d_{10}/d_{11}^2$ & $2/9$ & WZW \\
$h_{11}$ & $1/d_{10}$ & $1/2$ & WZW \\
OPE gap $\delta$ &
  $(d_{11}^2{-}d_{10}^3)/(d_{10} d_{11}^2)$ & $1/18$ & WZW \\
$h(\mathbf{7})$ & $d_{10}/(1+d_{10}^2)$ & $2/5$ & lock \\
$h(\mathbf{26})$ & $d_{10}\,d_{11}/(1+d_{11}^2)$ & $3/5$ & lock \\
$h_{\mathrm{bridge}}$ &
  $h(\mathbf{7})+h(\mathbf{26})$ & $1$ & lock \\
$c_{\mathrm{coset}}$ &
  $c(E_8){-}c(G_2){-}c(F_4)$ & $0$ & lock \\
$\dim(G_2)$ & $2\,n_7$ & $14$ & emb \\
$\dim(F_4)$ & $2\,n_{26}$ & $52$ & emb \\
$\dim(E_8)$ &
  $2n_7{+}2n_{26}{+}n_7 n_{26}$ & $248$ & emb \\
$N_{\mathrm{bridge}}$ & $n_7\cdot n_{26}$ & $182$ & emb \\
$N_{\mathrm{prim}}$ &
  $(d_{11}+1)(d_{11}+2)/2$ & $10$ & WZW \\
$D^2$ & $(d_{10}\,d_{11})^2$ & $36$ & WZW \\
$S_{00}$ & $1/(d_{10}\,d_{11})$ & $1/6$ & WZW \\
$f$ & $h_{\mathrm{bridge}}/(2\pi)$ & $1/(2\pi)$ & conv \\
$\alpha_{\mathrm{top}}$ &
  $1/(2\pi\,d_{10}^2\,d_{11})$ & $1/(24\pi)$ & MTC/conv \\
$\xi_{\mathrm{bridge}}$ &
  $\alpha_{\mathrm{top}}\!\cdot\! h_{\mathrm{bridge}}\!\cdot\!\langle v^2\rangle$ &
  $1/(48\pi)$ & bridge/conv \\
\bottomrule
\end{tabular}

\end{table}

\medskip
\noindent\emph{What the four integers count.}  The
quadruple is not a set of abstract labels.  Each integer
counts something definite.  The quantum dimensions
$d_{10}$ and $d_{11}$ are the Perron--Frobenius
eigenvalues of fusion with the fundamental and the
adjoint, the growth rates of the number of ways an
excitation of the $\mathrm{SU}(3)_3$ theory can split
and rejoin.  The
representation dimensions $n_7$ and $n_{26}$ count
algebraic directions, the dimension of the imaginary
octonions and of the traceless Albert algebra, the
spaces in which the structure lives.  Where $\pi$
appears, in the bridge self energy $f$, it enters
through the circumference of the worldsheet cylinder.
Every entry in Table~\ref{tab:rosetta} is assembled
from these counts alone.  The precise claim is that no
continuous free parameter enters anywhere.  What does
enter, beyond the four counts and $\pi$, are the stated
normalization conventions of
Section~\ref{sec:established} and, for the circulant
ratio, the identification of
Section~\ref{sec:identification}.  The per channel
accounting is given in
Section~\ref{sec:channels}.

\section{Identification and scoreboard}
\label{sec:identification}

Everything in Sections~\ref{sec:gate}--\ref{sec:rosetta}
is mathematics under the stated premises and the
normalization conventions of Sections~\ref{sec:circulant}
and~\ref{sec:bridge}.  We now state the physical
identification and test it.

\begin{quote}
\textbf{Identification (I).}
\emph{The charged lepton mass amplitude is represented
by a $\Z_3$ equivariant operator on the three family
labels in the center label basis
(Section~\ref{sec:lepton_branch}), and its amplitude
ratio and phase are exported constants of
Table~\ref{tab:rosetta}, read through the channel
assignment and normalization of
Section~\ref{sec:circulant} and with the phase in
radians.  The physical masses are
$m_s=\Delta_s^2$ at leading order in the electromagnetic
coupling.}
\end{quote}

\noindent
Under I, the exported constants acquire physical
identifications.  Table~\ref{tab:scoreboard} lists
the exported constants this paper reads physically,
with two structural theorems for reference.  The
bridge constants of Table~\ref{tab:rosetta} are not
read physically here.  The circulant structure of
Section~\ref{sec:circulant} is the algebraic skeleton
of the Koide relation in the Brannen
parameterization~\cite{Koide1982,Brannen2006}.

\begin{table}[ht]
\centering
\caption{Scoreboard.  Each row maps an exported
constant to a physical identification.
``Tension'' is the deviation between the
exact exported value and PDG~2024
data~\cite{PDG2024}, in standard deviations.
``Thm'' = derived as a theorem in
Sections~\ref{sec:gate}--\ref{sec:locks}.
``I'' = identified under the identification of
this section.}
\label{tab:scoreboard}
\small
\begin{tabular}{@{}lllll@{}}
\toprule
Exported & Value & Identification & Tension & Status \\
\midrule
$Q_0$ & $2/3$ &
  Koide ratio~\cite{Koide1982} &
  $0.4\sigma$ & I \\
$h_{10}$ & $2/9$ &
  Brannen phase~\cite{Brannen2006} &
  $0.4\sigma$ & I \\
$h_{\mathrm{bridge}}$ & $1$ &
  marginality &
  -- & Thm \\
$c_{\mathrm{coset}}$ & $0$ &
  topological coset &
  -- & Thm \\
\bottomrule
\end{tabular}
\end{table}


\subsection{The charged lepton branch}
\label{sec:lepton_branch}

Throughout this section, $\Delta$ is the internal
family space mass amplitude operator, not the Dirac
mass matrix itself.  The physical charged lepton mass
matrix is $M=\Delta^\dagger\Delta$, so the masses are
$m_s=|\Delta_s|^2$.  Lorentz spin and electroweak
charges live on the ordinary charged lepton fields.
After electroweak symmetry breaking $M$ appears in the
scalar Dirac mass term $-\bar e_R M e_L+\mathrm{h.c.}$
Any Dirac mass matrix can be brought to Hermitian
positive form by a biunitary change of basis, and $M$
denotes that form.  Since $M$ is Hermitian and positive,
$\Delta$ is taken as its positive square root,
$\Delta=M^{1/2}$.  A
function of $M$ commutes with every operator that
commutes with $M$, so the cyclic condition below holds
for $\Delta$ exactly when it holds for $M$, and
$\Delta_s=\sqrt{m_s}>0$.

\paragraph{The three family labels.}
Let $S$ be the cyclic shift on the three relative
center labels, $S|m\rangle=|m+1\rangle$, with the labels
carried by the center points $P_m$ below.  Here $S$ is
the cyclic shift, not the modular $S$ matrix.  The three
charged lepton mass eigenstates are
the eigenvectors of $S$, labeled by $s$ in
Eq.~\eqref{eq:closed_cosine}, and the cosine form is
carried by $\Delta=M^{1/2}$.

\paragraph{The direct path keeps a label.}
The direct microscopic path asks whether finite
$G_2\to\mathrm{SU}(3)$ dynamics already erases the
center label.  It does not.  On the three embedded
$\mathrm{SU}(3)$ center points $P_m=\omega^m I$,
$\omega=e^{2\pi i/3}$, the branchings
$\mathbf{7}\to\mathbf{1}\oplus\mathbf{3}\oplus\bar{\mathbf{3}}$
and
$\mathbf{14}\to\mathbf{8}\oplus\mathbf{3}\oplus\bar{\mathbf{3}}$
give, in the standard octonionic realization of $G_2$
and its $\mathrm{SU}(3)$
stabilizer~\cite{Baez,SalamonWalpuski2010},
\begin{equation}
  \chi_{\mathbf{3}}(P_m)+\chi_{\bar{\mathbf{3}}}(P_m)
  =3\omega^m+3\omega^{-m}=6v_m,
  \label{eq:center_restriction}
\end{equation}
with $\chi_{\mathbf{7}}(P_m)=1+6v_m$ and
$\chi_{\mathbf{14}}(P_m)=8+6v_m$, where
$v=(1,-\tfrac{1}{2},-\tfrac{1}{2})$ is the center
harmonic of Proposition~\ref{prop:forgetting}.  As an
illustration in a finite temperature setting, the same
harmonic appears in the finite broken vector
determinant, carried by the broken vectors $X$, the
$\mathbf{3}\oplus\bar{\mathbf{3}}$ of the $\mathbf{14}$.
For a massive bosonic field with $\mu=M_X/T_X$, the
finite temperature worldline weights are $w_n(\mu)=(\mu^2/n^2)K_2(n\mu)$, with $K_2$ the
modified Bessel function.  Up to an overall positive
normalization, the broken vector center profile is
\begin{equation}
  \Gamma_X(m;\mu)=
  3\sum_{n\ge1}w_n(\mu)
  \bigl(\chi_{\mathbf{3}}(P_m^n)
  +\chi_{\bar{\mathbf{3}}}(P_m^n)\bigr).
\end{equation}
For $n\equiv0\pmod3$ the character contribution is
scalar.  For $n\equiv1,2\pmod3$ it is proportional to
$v_m$.  Therefore
\begin{equation}
  \Gamma_X(m;\mu)=\Gamma_0(\mu)+\eta_v(\mu)\,v_m,
\end{equation}
with
\begin{equation}
  \eta_v(\mu)=
  18\!\!\sum_{\substack{n\ge1\\ n\not\equiv0\;(3)}}\!\!
  \frac{\mu^2}{n^2}K_2(n\mu)>0
  \label{eq:eta_v}
\end{equation}
for every finite $\mu>0$.  The direct finite path
therefore keeps a sector label, and its coefficient
$\eta_v(\mu)$ varies continuously with $\mu$.  The
direct path carries a continuous parameter and fails
the closure criterion of Section~\ref{sec:intro}.  The mass operator on
this path is not circulant. It retains $\diag(v)$ and
does not close on cyclic data alone.

\paragraph{The branch that closes.}
Since the obstacle is the residual label that
distinguishes the identity sector, the natural next
step is to ask what branch erases exactly that
distinction while keeping the three sector structure.
The branch that closes keeps only the cyclic
three sector data.  As motivation, the physical
content is that the
confined sector does not spontaneously break its own
$\Z_3$ center symmetry. It treats the three center
labels democratically, just as the center symmetric
confined regime of pure $\mathrm{SU}(3)$ Yang--Mills
preserves the center rather than selecting a vacuum.
The admissible mass operator must respect the cyclic
action that permutes the three $\Z_3$ sectors.  With
$S$ the cyclic shift, $S|m\rangle=|m+1\rangle$, the
closed mass algebra is the $\Z_3$ equivariant algebra
\begin{equation}
  [\Delta,S]=0.
  \label{eq:equivariance}
\end{equation}
Any operator satisfying Eq.~\eqref{eq:equivariance} is
circulant. It preserves the cyclic relation among the
three labels while excluding the noncirculant term
$\diag(v)$.  Cyclic averaging of a center valued
operator,
$E_G(O)=\tfrac{1}{3}\sum_{r=0}^{2}S^rOS^{-r}$, makes
this explicit.  For a diagonal finite $G_2$ remnant
$D=\diag(a+bv)$ one obtains
\begin{equation}
  E_G(D)=aI,\qquad E_G(v)=0,\qquad
  E_G(v^2)=\tfrac{1}{2}I,
\end{equation}
the operator form of Proposition~\ref{prop:forgetting}.
Thus the same $v$ harmonic that is a genuine
obstruction on the bare finite path is demoted to
scalar local normalization after the exact cyclic
boundary datum is supplied.
Diagonalizing the cyclic mass operator in the Fourier
basis gives
\begin{equation}
  \Delta_s=A+B\cos\Bigl(\theta+\frac{2\pi s}{3}\Bigr),
  \qquad s=0,1,2.
  \label{eq:closed_cosine}
\end{equation}

\paragraph{The full RCFT certificate.}
The same label free condition extends to the full RCFT
layer. Modular invariants that erase the center label
are compatible conditions.  Those that retain it are
not.  In
the complete nonnegative integer $\mathrm{SU}(3)_3$
modular invariant menu with
$Z_{00}=1$~\cite{Gannon1994,Gannon1996,Gannon1997LevelTwoThree,DiFrancesco},
\begin{equation}
  A_{\mathrm{diag}},\qquad A_{\mathrm{conj}},\qquad
  D^{(6)}
\end{equation}
are the only candidates.  The first two have vacuum
row $\{1\}$ and leave the child center harmonic
visible.  The
$D^{(6)}$ invariant has
\begin{equation}
  Z_{D^{(6)}}=|\chi_1+\chi_J+\chi_{J^2}|^2+3|\chi_8|^2,
  \label{eq:d6}
\end{equation}
with $Z_{1,J}=1$ and $Z_{8,8}=3$.  This is the standard
level three $\mathrm{SU}(3)$ simple current
extension/fixed point resolution
invariant~\cite{SchellekensYankielowicz}.  These
witnesses select the simple current algebra
$\mathcal{A}_3=1+J+J^2$ of R3
(Proposition~\ref{prop:level}) and give the same cyclic
averaging $E_G$.  The
first witness says that the vacuum row contains the
full simple current orbit $\{1,J,J^2\}$.  The second is
the fixed point resolution test for the
$\mathbf{8}=(1,1)$ object.  Of the three invariants,
only $D^{(6)}$ erases the label, so the cyclic
condition~\eqref{eq:equivariance} is the one the menu
admits.  The three invariants differ in their
left/right pairing and boundary interpretation, but
they share the chiral data entering the mass
prediction.  The ratio and phase depend only on this
shared chiral data.

\paragraph{Boundary conditions.}
$\mathrm{Tr}\,Z_{D^{(6)}}=6$ gives six boundary
conditions.  For the theory built on
$\mathcal{A}_3=1+J+J^2$ they are the simple
$\mathcal{A}_3$ modules: $\mathcal{A}_3$ itself, the
induced modules $\mathcal{A}_3\otimes(1,0)$ and
$\mathcal{A}_3\otimes(0,1)$, and the three summands into
which $\mathcal{A}_3\otimes(1,1)=3\,(1,1)$ resolves.
Their dimensions relative to $\mathcal{A}_3$ are
$(1,2,2,1,1,1)$.  In this order the fundamental acts by
the nimrep (nonnegative integer matrix representation)
of the $D^{(6)}$ graph, the $\Z_3$ orbifold of
$A^{(6)}$~\cite{BPPZ1999,EvansPugh2009},
\begin{equation}
  n_{(1,0)} =
  \begin{pmatrix}
  0 & 1 & 0 & 0 & 0 & 0 \\
  0 & 0 & 2 & 0 & 0 & 0 \\
  1 & 0 & 0 & 1 & 1 & 1 \\
  0 & 1 & 0 & 0 & 0 & 0 \\
  0 & 1 & 0 & 0 & 0 & 0 \\
  0 & 1 & 0 & 0 & 0 & 0
  \end{pmatrix},
  \label{eq:nimrep}
\end{equation}
with Perron--Frobenius eigenvalue $d_{10}=2$ on the
vector $(1,2,2,1,1,1)$ and eigenvalues
$\{2,-1\pm i\sqrt{3},0,0,0\}$, the roots of
$\lambda^3(\lambda^3-8)$.  The simple current acts
trivially on every boundary state,
\begin{equation}
  n_{(3,0)}=I_6,
  \label{eq:simple_current_trivial}
\end{equation}
and $n_{(2,1)}=n_{(1,0)}$.  The boundary condition
$\mathcal{A}_3$ has $(n_\lambda)_{11}=Z_{\lambda0}$, so its
open string spectrum is the vacuum row $1+J+J^2$ and
contains no $(1,1)$.  The adjoint nimrep
$n_{(1,1)}=n_{(1,0)}n_{(0,1)}-I_6$ acts as $3$ on each
induced module and, on $\mathcal{A}_3$ and the three
fixed point summands, as the all ones matrix minus the
identity, with eigenvalues $3$ and $-1$, each three
times.  No boundary condition carries a center label.
This is the label free condition stated on the
boundary conditions.
The same bulk spectrum also admits the isospectral
$D^{(6)*}$ nimrep~\cite{BPPZ1999}, in which every
boundary condition has $(1,1)$ in its own spectrum, so
none of them is $\mathcal{A}_3$.  It is not the boundary
theory of the simple current algebra.

\paragraph{The circulant identity.}
Let $\Delta_s$ be the positive triplet of
Eq.~\eqref{eq:closed_cosine}.  Because
$\sum_s\cos(\theta+2\pi s/3)=0$ and
$\sum_s\cos^2(\theta+2\pi s/3)=3/2$ for every $\theta$,
\begin{equation}
  Q=\frac{\sum_s m_s}{(\sum_s\sqrt{m_s})^2}
  =\frac{3A^2+\tfrac{3}{2}B^2}{9A^2}
  =\frac{1}{3}+\frac{B^2}{6A^2}.
  \label{eq:bdg_koide}
\end{equation}
$Q$ does not depend on $\theta$.  On the positive
branch, $Q=2/3$ if and only if $|B/A|=\sqrt{2}$, and the
amplitude ratio of Section~\ref{sec:circulant},
$|B/A|=\sqrt{d_{10}}$, gives $Q_0=d_{10}/d_{11}=2/3$
(Eq.~\eqref{eq:Q0}).  A normalization of the triplet
therefore fixes the amplitude and can never fix the
phase.  The phase is fixed separately.

\paragraph{The phase.}
The weight $h_{10}=d_{10}/d_{11}^2=2/9$ is derived
(Proposition~\ref{prop:weights}).  The mass phase
$\theta=h_{10}$, read in radians, is identified.  It is
not a phase of the modular data.  Every phase that
$\mathrm{SU}(3)_3$ produces, the twists $e^{2\pi ih}$,
the entries of $T$ and the braiding eigenvalues
$e^{i\pi(h_k-h_i-h_j)}$, is a root of unity, and the
spectrum of Eq.~\eqref{eq:closed_cosine} sees $\theta$
only through $\cos3\theta$.  Since $\cos(2/3)$ is
transcendental by the Lindemann--Weierstrass theorem,
no algebraic expression in the modular data equals it.
At $B/A=\sqrt{2}$ the three amplitudes are positive and
distinct exactly when $0<|\theta\bmod 2\pi/3|<\pi/12$,
with $\theta\bmod 2\pi/3$ taken in $(-\pi/3,\pi/3]$.
Of the native phases, this window leaves one class,
$\theta\equiv\pi/18$, the braiding eigenvalue of
$\mathbf{3}\otimes\bar{\mathbf{3}}\to\mathbf{8}$, which
gives $m_\mu/m_e=32.2$, so the measured ratio removes
it.  The identified reading takes the weight itself as
the angle.  Among the readings
$h$, $\pi h$ and $2\pi h$ of the five nonzero weights
of $\mathrm{SU}(3)_3$, it is the only one inside the
window, and $\theta=2/9$ lies close to its edge, with
the electron near the positivity boundary.  The menu of
readings $h$, $\pi h$ and $2\pi h$ is a stated choice.

\noindent
The two testable identifications are:

\emph{Koide ratio.}
The circulant parameter $Q_0=d_{10}/d_{11}=2/3$
(Eq.~\eqref{eq:Q0}), under I, identifies with the
Koide relation~\cite{Koide1982,Koide1983}
$(m_e+m_\mu+m_\tau)/(\sqrt{m_e}+\sqrt{m_\mu}
+\sqrt{m_\tau})^2 = 2/3$, which the measured pole
masses satisfy to high precision.  Computed from the
PDG masses~\cite{PDG2024}, $Q=0.666664(5)$.  The running masses of
charged leptons fail in satisfying the
relation~\cite{XingZhang2006}, and the masses used
throughout are the pole masses.  Given the precisely
known $m_e$ and $m_\mu$~\cite{PDG2024}, the exact value
$Q_0=2/3$ requires
$m_\tau = 1776.97\;\mathrm{MeV}$.  The PDG~2024
value is
$m_\tau = 1776.93\pm 0.09\;\mathrm{MeV}$~\cite{PDG2024},
$0.4\sigma$ below.

\emph{Brannen phase.}
The fundamental conformal weight
$h_{10}=d_{10}/d_{11}^2=2/9$
(Eq.~\eqref{eq:h10}), under I, identifies with the
Brannen phase $\theta=2/9$ in the parameterization
$\sqrt{m_s}\propto 1+\sqrt{2}\cos(\theta+2\pi s/3)$
\cite{Brannen2006}.  Given $m_e$ and $m_\mu$, and with
the amplitude left free, the exact value $\theta=2/9$
requires $m_\tau = 1776.97\;\mathrm{MeV}$, again
$0.4\sigma$ from PDG~2024.  The fitted amplitude returns
$\sqrt{2}$ to a relative $2\times10^{-7}$.  Both identifications
converge on the same $m_\tau$ to within
$0.003\;\mathrm{MeV}$.  The two routes test one
measurement, and it lies at $0.4\sigma$.

Imposing $|B/A|=\sqrt{2}$ and $\theta=2/9$
simultaneously overdetermines the spectrum.  With
$m_e$ as the only input it returns
$m_\mu/m_e=206.7703$ against the measured
$206.7683$, a relative difference of
$1.0\times10^{-5}$.  The ratio is measured to
$2\times10^{-8}$~\cite{PDG2024}, so the difference is about $440$
standard deviations.  Read the other way, with
$|B/A|=\sqrt{2}$ fixed the measured ratio requires
$\theta=2/9-1.75\times10^{-7}$.  The two identifications
are therefore tested one at a time, each with the
amplitude or the third mass free.  With
$B/A=\sqrt{2}$ and $\theta=2/9$ fixed, the largest
ratio level residual is about
$3\times10^{-3}\%$.  None of the data entering the
formula contains $\alpha$, so the formula is the leading
order in the electromagnetic coupling.  The ratio
residual of the joint reading equals
$7.3\,(\alpha/2\pi)^2$, second order in $\alpha$, and
the electromagnetic effects at that order lie outside
this paper.  That the pole masses satisfy the relation
far more closely than first order electromagnetic
effects, of relative size
$\alpha(0)/(2\pi)\approx1.2\times10^{-3}$, would
suggest is the observation behind the family gauge
model of Sumino~\cite{Sumino2009a,Sumino2009b}.

Theoretical attempts to derive the relation include the
geometric interpretation of Foot~\cite{Foot1994} and
Esposito--Santorelli~\cite{EspositoSantorelli1995}, the
family gauge model of
Sumino~\cite{Sumino2009a,Sumino2009b,KoideSumino2017},
the discrete flavor proposals of Ma~\cite{Ma2007} and
Koide~\cite{KoideS4SU3}, the empirical
$\Z_3$ symmetric parameterization of
\.Zenczykowski~\cite{Zenczykowski2012,Zenczykowski2013},
the trigonometric extension of
Brannen~\cite{Brannen2006}, and the
exceptional Jordan algebra ladder of
Singh~\cite{Singh2025}, surveyed in
Ref.~\onlinecite{RiveroGsponer2005}.  The present paper
differs from these in placing the derivation at the
level of the chiral $\mathrm{SU}(3)_3$ modular tensor
category.  To our knowledge, this is the first
derivation of $Q=2/3$ from the chiral $\mathrm{SU}(3)_3$
data together with octonionic $G_2/\mathrm{SU}(3)$
channel normalization, and it further identifies the
phase from the same branch data.  The value
$m_\tau=1776.97$~MeV is the one the relation itself has
implied since 1982~\cite{Koide1982}.  What is new is that
both numbers come from one structure with no continuous
fitted
parameter.

\paragraph{Falsification.}
The proposal is falsifiable.  It would fail if a
measurement gave $Q_{\mathrm{exp}}\neq 2/3$ at five
sigma or $\theta_{\mathrm{exp}}\neq 2/9$ at five sigma,
each computed from the three measured masses with the
amplitude free.  The theorem of
Sections~\ref{sec:gate}--\ref{sec:rosetta} would stand
in either case.  The $D^{(6)}$ certificate is
independently testable. A direct partition function
calculation can confirm or rule out $Z_{1,J}=1$,
equivalently $Z_{8,8}=3$.  The identification is
tested here on the charged leptons.  Quarks, mixing,
neutrinos, gravity and the absolute mass scale lie
outside this paper.

\section{Discussion}
\label{sec:discussion}

\subsection{Summary of results}

Three requirements (R1--R3) define a class of theories,
namely
those that seek a zero parameter octonionic unification.
The main result (Theorem~\ref{thm:main}) proves
that the class has a unique algebraic engine,
$E_8(1)\supset G_2(1)\times F_4(1)$, with data
$(7,26,2,3)$.  The exhaustion theorem
(Theorem~\ref{thm:exhaustion}) eliminates all seven
maximal alternatives within the classified conformal
embeddings of $E_8(1)$, and
Proposition~\ref{prop:nonmaximal} the nonmaximal
ones.  Two standard conditions select the same engine
without a lattice, a rank or the octonions: a
holomorphic vertex operator algebra generated by a
simple Lie algebra of weight one currents
(Proposition~\ref{prop:onefield}), and trivial centers
for the factors of the conformal subalgebra
(Proposition~\ref{prop:trivial_center}).  The level
selected by R3 is the only level at which Lock~1 holds
(Proposition~\ref{prop:level}).  The Rosetta dictionary
(Table~\ref{tab:rosetta}) collects the exported
constants.  The charged lepton mass operator that
forgets the emergent label is the one the $D^{(6)}$
invariant certifies (Section~\ref{sec:lepton_branch}).
The identification (Section~\ref{sec:identification})
is tested against the measured tau mass by two routes,
one identification at a time, and survives.

\subsection{Closure and rigidity}

Read in reverse, the derivation is a gate.  Each step
is a uniqueness theorem or a stated premise, so the
chain has no branch points forward and no escape in
reverse.  The
overdetermination has two layers. The upstream
derivation pins each integer individually (global
uniqueness), and the perturbation table of
Section~\ref{sec:closure_id} shows that every
neighboring quadruple breaks at least one lock (local
isolation).  Together they show that $(7,26,2,3)$ is
pinned upstream and locally isolated.

This is what makes the integers a gate rather
than a fit.  Any downstream construction from this
embedding must draw on the same algebraic data
(Table~\ref{tab:rosetta}), and a framework that
reproduced one sector but landed on a different
quadruple would contradict this dictionary.  The direct finite
$G_2\to\mathrm{SU}(3)$ path, by contrast, leaves the
coefficient $\eta_v(\mu)$ of Eq.~\eqref{eq:eta_v}
undetermined and does not close.
The $\Z_3$ equivariant path eliminates it, and
closure is checkable. One lists the required
coefficients, traces each to the algebra, and
verifies that none is left free.

\subsection{Why these requirements}

A natural objection is that R1--R3 have been chosen to
select the desired structure.  The paper's answer is
structural, not circular.

R1 is not a modeling choice.  It is the definition of
what ``zero free parameters'' means for a lattice
vertex operator algebra.  Each axiom has a stated
reason.  Without evenness, operator dimensions are half
integer and locality fails.  Without unimodularity,
coherence channels have no partners.  Minimality
excludes reducible lattices.  The same selection follows from
Definition~\ref{def:onefield}, which assumes no lattice
and no rank (Proposition~\ref{prop:onefield} and
Remark~\ref{rem:onefield}).  No axiom is added to reach
$E_8$.
On the
candidate table of Section~\ref{sec:gate} a drop one
scan separates two roles.  Unimodularity removes $A_8$
and $D_8$.  Minimality removes $D_{16}^+$ (and
$E_8\oplus E_8$, $\Lambda_{24}$).  Evenness removes
$I_8$.  Integrality and positive definiteness remove no
candidate on this table. Every candidate already
satisfies them, and their role is to make the vertex
operator algebra well defined.

R2 is demoted by the exhaustion theorem
(Corollary~\ref{cor:R2}).  Even without requiring
octonionic automorphism groups, $G_2(1)\times F_4(1)$
is the unique embedding that passes the gate. By
Proposition~\ref{prop:nonmaximal} it is the only
subalgebra of $E_8(1)$ whose factors satisfy the
Sugawara lock.
R2 can therefore be replaced, either by Lock~1 used as
a criterion or by trivial centers.  Stated without the
octonions, R2 is the trivial center condition of
Proposition~\ref{prop:trivial_center}, which selects
$G_2(1)\times F_4(1)$ by central charge alone.

With R1 and R2 as stated, R3 is the one requirement no
theorem replaces.  With P1, P2 and trivial centers in
their place, it is P2 applied to the extension
(Proposition~\ref{prop:level}(iii)).  R3 is the demand
that
the $\Z_3$ close through a dimension one current
rather than a higher spin $W$-algebra generator.  It
is stated as such.  It removes a discrete choice, as
axiom~5 of R1 does.  Its justification is testable. At
$k\geq 6$ the extending field has $h_J\geq 2$, its only
currents are the eight of $\mathrm{SU}(3)$, Lock~1
fails, and the gate fails to close
(Proposition~\ref{prop:level}).  The question is not
whether R3 is ad hoc but whether it is true, and that is
decided by whether the charged lepton sector closes
with the data it produces
(Section~\ref{sec:identification}).
The gate is a necessary condition. If any octonionic
theory in the class defined by R1--R3 is to fix its
dimensionless data across all sectors with zero
continuous parameters, it is forced through this
engine.  Uniqueness is the mathematical
claim.  The physical claim is that the charged lepton
sector runs on this engine
(Section~\ref{sec:identification}).

\subsection{Algebraic channels and their integer content}
\label{sec:channels}

The Rosetta dictionary (Table~\ref{tab:rosetta})
organizes into four algebraic channels
(Table~\ref{tab:channels}), each governed
by a distinct combination of the four integers.
Everything stated below is derived in
Sections~\ref{sec:n7}--\ref{sec:bridge}.

\emph{$G_2/\mathrm{SU}(3)$ channel}
(governed by $n_7$, $d_{10}$, $d_{11}$).
The branching
$\mathbf{7}\to\mathbf{3}\oplus\bar{\mathbf{3}}
\oplus\mathbf{1}$ under $\mathrm{SU}(3)\subset G_2$
produces two Clebsch--Gordan maps with ratio
$|C_{\bar 3}|/|C_1|=\sqrt{d_{10}}$
(Section~\ref{sec:wzw}).  Combined with the channel
weight $W = 1/d_{10}$, this fixes the amplitude
ratio $B/A = \sqrt{d_{10}}$ and the circulant
parameter $Q_0 = d_{10}/d_{11} = 2/3$.  The
fundamental conformal weight
$h_{10} = d_{10}/d_{11}^2 = 2/9$
(Proposition~\ref{prop:weights}) completes this
channel's data.

\emph{$F_4/\Spin(8)$ channel}
(governed by $n_{26}$, $d_{10}$, $d_{11}$).
The triality decomposition
$\mathbf{26}\to\mathbf{8}_v\oplus\mathbf{8}_s
\oplus\mathbf{8}_c\oplus 2\cdot\mathbf{1}$
(Lemma~\ref{lem:triality}) gives three inequivalent
$\Spin(8)$ octets with total Dynkin index
$\ell(\mathbf{26}) = d_{11}$ and Casimir
$C_2(\mathbf{26}) = d_{10}\,d_{11}$.

\emph{$\mathrm{SU}(3)_3$ fusion channel}
(governed by $d_{10}$, $d_{11}$).
The $10$ primaries carry quantum dimensions
$d_\lambda \in \{1, d_{10}, d_{11}\}$, the total
quantum dimension is $D^2 = (d_{10}\,d_{11})^2$,
the conformal weights
$h_{10} = d_{10}/d_{11}^2$,
$h_{11} = 1/d_{10}$, and their gap
$\delta = 1/(d_{10}\,d_{11}^2)$ are fixed, and the
Kac--Peterson $S$-matrix is determined
(Section~\ref{sec:wzw}).

\emph{Bridge channel}
(governed by $n_7$, $n_{26}$, $d_{10}$, $d_{11}$,
$\pi$).
The $(\mathbf{7},\mathbf{26})$ sector has
$N_{\mathrm{bridge}} = n_7\,n_{26} = 182$ modes,
conformal weight $h_{\mathrm{bridge}} = 1$ (Lock~2),
topological coset $c_{\mathrm{coset}} = 0$ (Lock~3),
protected forgetting
$PV^2P = P/d_{10}$
(Proposition~\ref{prop:forgetting}), and
self energy $f = 1/(2\pi)$
(Proposition~\ref{prop:self_interference}).
All four integers appear.

\begin{table}[ht]
\centering
\caption{Integer content of each algebraic channel.
Every column contains at least two entries.}
\label{tab:channels}
\small
\begin{tabular}{@{}lcccc@{}}
\toprule
Channel & $n_7$ & $n_{26}$ & $d_{10}$ & $d_{11}$ \\
\midrule
$G_2/\mathrm{SU}(3)$ & $\bullet$ & & $\bullet$ & $\bullet$ \\
$F_4/\Spin(8)$ & & $\bullet$ & $\bullet$ & $\bullet$ \\
$\mathrm{SU}(3)_3$ fusion & & & $\bullet$ & $\bullet$ \\
Bridge & $\bullet$ & $\bullet$ & $\bullet$ & $\bullet$ \\
\bottomrule
\end{tabular}
\end{table}

\noindent
Every column contains at least two entries. No integer
is private to a single channel.  Any downstream
construction that adopts this embedding together with
R3 and the stated conventions, whether it addresses
leptons, quarks, mixing, or gravity, draws on one or
more of these channels and therefore inherits the
same integers.  The gate constrains not because it names
physical sectors but because it determines the
algebraic data that such a sector draws on.

To be concrete, under the identification of
Section~\ref{sec:identification}, the charged lepton
mass operator uses the circulant
parameter $Q_0=d_{10}/d_{11}=2/3$, the phase
$h_{10}=d_{10}/d_{11}^2=2/9$, and the cyclic
condition $[\Delta,S]=0$, which keeps the center
harmonic $(1,-\tfrac{1}{2},-\tfrac{1}{2})$ of
Proposition~\ref{prop:forgetting} out of the mass
operator.  A coupling
constant routed through the bridge sector uses
the topological coupling
$\alpha_{\mathrm{top}}=1/(24\pi)$
(Proposition~\ref{prop:topo_coupling}), the
self energy $f=1/(2\pi)$, and the bridge coupling
$\xi_{\mathrm{bridge}}=1/(48\pi)$
(Proposition~\ref{prop:xi_bridge}).  These bridge
constants are not read physically in this paper.  No
additional free parameter enters at the gate level.

\subsection{What would kill the program}
\label{sec:falsifiers}

Two outcomes would invalidate the identification
without affecting the theorem:
(i)~a five sigma deviation of $Q_{\mathrm{exp}}$
from~$2/3$, for example a tau mass five standard
deviations from $1776.97$~MeV, or
(ii)~a five sigma deviation of
$\theta_{\mathrm{exp}}$ from $2/9$.  Three outcomes
would invalidate the mathematical structure itself:
(iii)~a subalgebra of
$E_8(1)$ other than $G_2(1)\times F_4(1)$ whose factors
have dual Coxeter numbers $4$ and $9$ (excluded by the
central charge bound of
Proposition~\ref{prop:nonmaximal}, so finding one would
require an error in the Sugawara formula or in the
unitarity of the coset), or (iv)~a lattice
satisfying all five axioms of
Definition~\ref{def:gate} other than $E_8$ (this
would require an error in the Mordell--Serre
classification), or (v)~a strongly rational
holomorphic vertex operator algebra generated by a
simple weight one Lie algebra other than $E_8(1)$
(excluded by Proposition~\ref{prop:onefield}, so finding
one would require an error in the module classification
of Frenkel and Zhu).  The five sigma criteria are stated on
$Q$ and $\theta$ computed from the three measured masses
with the amplitude free, one identification at a time.
Imposed together, $|B/A|=\sqrt{2}$ and $\theta=2/9$
miss the measured $m_\mu/m_e$ by $1.0\times10^{-5}$,
about $440$ standard deviations.  This residual is of
second order in $\alpha$, beyond the leading order at
which the identification is stated
(Section~\ref{sec:identification}).  The identification
is tested here on the charged leptons.  Quarks, mixing,
neutrinos, gravity and the absolute mass scale lie
outside this paper.  Their extension from the same
engine, including the second order electromagnetic term
of the charged lepton spectrum, is developed in an
accompanying open repository~\cite{OneField}.  No
result of the present paper depends on it.

\subsection{What is established and what is not}
\label{sec:established}

Established under the stated premises: the selection of $E_8$
by the five axioms (classical results, cited in
Section~\ref{sec:gate}).  The uniqueness of
$G_2(1)\times F_4(1)$ among all conformal embeddings
of $E_8(1)$ (exhaustion theorem and
Proposition~\ref{prop:nonmaximal},
Section~\ref{sec:exhaustion}).  The three locks,
the closure identity, and the local isolation
property of $(7,26,2,3)$ under formal perturbation
(Section~\ref{sec:locks}).  The demotion of R2 to a
corollary (Corollary~\ref{cor:R2}).  The selection of
$E_8(1)$ by holomorphy and generation by currents
(Proposition~\ref{prop:onefield}),
of $G_2(1)\times F_4(1)$ by trivial centers
(Proposition~\ref{prop:trivial_center}), of the level by
R3 and independently by Lock~1
(Proposition~\ref{prop:level}), and of $\mathrm{SU}(3)$
over $\mathrm{SO}(4)$ (Remark~\ref{rem:so4}).  The
$D^{(6)}$ certificate, that among the $\mathrm{SU}(3)_3$
modular invariants with $Z_{00}=1$, only $D^{(6)}$ erases
the center label (Section~\ref{sec:lepton_branch}).
And every Rosetta entry
(Table~\ref{tab:rosetta}), given the stated
conventions of the next paragraph and, for the
circulant ratio, the identification of
Section~\ref{sec:identification}.

Established as definitions, used downstream with the
status of conventions: the fractional self energy
(Definition~\ref{def:f}), the effective bridge coupling
$g^2=D^2_{\mathrm{local}}$ (Section~\ref{sec:bridge}),
and the topological coupling
(Definition~\ref{def:topo_coupling}).

Identified, with the alternatives they exclude stated:
the
charged lepton mass amplitude as the cyclic operator
$\Delta=M^{1/2}$ with $[\Delta,S]=0$, its amplitude ratio
$|B/A|=\sqrt{d_{10}}$ through the channel normalization
$W=1/d_\lambda$ and the channel assignment of
Section~\ref{sec:circulant}, and its phase $\theta=h_{10}$ read in radians, which is
not a phase of the modular data
(Section~\ref{sec:lepton_branch}).

The physical claim rests on the identification of
Section~\ref{sec:identification}, and it survives the
charged lepton test there.  A branch that is complete at
the charged lepton layer may still fail a later
interaction test, so the branch constructed here is a
candidate solution that subsequent layers can refine or
reject.  The physical glosses attached to
the five lattice axioms (Section~\ref{sec:requirements})
are motivation, not part of any proof.  Nothing in
Sections~\ref{sec:gate}--\ref{sec:rosetta} depends on
them.

\begin{acknowledgments}
The author thanks the open source mathematical community
for access to representation theory databases that aided
in verifying the WZW data.
\end{acknowledgments}

\section*{Data Availability}
No new data were created in this study.  The measured
masses used in Section~\ref{sec:identification} are
taken from Ref.~\onlinecite{PDG2024}.  The author has
no conflicts to disclose.

\bibliography{references}

\end{document}